\documentclass[twocolumn,floatfix,prl,aps,showpacs,superscriptaddress]{revtex4-2}
\usepackage{graphicx,amsmath,amssymb,color,nicefrac,multirow,makecell,ragged2e,multirow,arydshln}
\usepackage[unicode=true,colorlinks=true,linkcolor=blue,citecolor=blue,urlcolor=blue]{hyperref}
\usepackage[titletoc,title]{appendix}
\usepackage{lipsum}
\usepackage{tikz}
\usepackage{comment}
\usepackage{placeins}
\graphicspath{{./}{model_figures/}{supplementary_figures/}}
\usepackage{bibunits}

\newcommand{\be}{\begin{equation}}
\newcommand{\ee}{\end{equation}}

\newcommand{\ba}{\begin{eqnarray}}
\newcommand{\ea}{\end{eqnarray}}

\def\beq{\begin{eqnarray}}
\def\eeq{\end{eqnarray}}

\makeatletter
\newcommand*{\rom}[1]{\expandafter\@slowromancap\romannumeral #1@}
\makeatother

\usepackage{bm,physics,enumerate,booktabs,ulem}

\newcommand{\lB}{l_B}

\usepackage{orcidlink}

\AtBeginDocument{%
    \setlength{\textfloatsep}{8pt plus 2pt minus 2pt}%
    \setlength{\dbltextfloatsep}{8pt plus 2pt minus 2pt}%
    \setlength{\floatsep}{6pt plus 2pt minus 2pt}%
    \setlength{\dblfloatsep}{6pt plus 2pt minus 2pt}%
    \setlength{\intextsep}{6pt plus 2pt minus 2pt}%
    \setlength{\abovecaptionskip}{3pt}%
    \setlength{\belowcaptionskip}{1pt}%
}

\newcommand{\phasepanel}[3]{%
    \begin{minipage}[t]{#1}
        \vspace{0pt}%
        \noindent
        \makebox[\linewidth][l]{\footnotesize\strut #2}%
        \par
        \nointerlineskip
        \vspace{0.2mm}%
        \centering
        \includegraphics[width=\linewidth]{#3}%
        \par
    \end{minipage}%
}

\newcommand{\prlheading}[1]{\par\noindent\textit{#1.---}\enspace\ignorespaces}

\begin{document}

\title{
Fractional quantum Hall liquid--superfluid transition for bosons in the lowest Landau level
}

\author{Subhradeep Mahata}
\affiliation{Department of Physics, 104 Davey Lab, The Pennsylvania State University, University Park, Pennsylvania 16802, USA}
\author{Koji Kudo}
\affiliation{Department of Physics, Kyushu University, Fukuoka 819-0395, Japan}
\author{J. K. Jain\orcidlink{0000-0003-0082-5881}}
\affiliation{Department of Physics, 104 Davey Lab, The Pennsylvania State University, University Park, Pennsylvania 16802, USA}
\affiliation{Center for Theory of Emergent Quantum Matter, The Pennsylvania State University, University Park, Pennsylvania 16802, USA}
\affiliation{Lodha Theoretical Physics Institute, 17th Floor, Lodha NCP Supremus, Wadala (E), Mumbai 400037, India}


\begin{abstract}
Bosons in the lowest Landau level (LLL) have long been
known, theoretically, to exhibit the fractional quantum Hall effect
(FQHE). In an exact-diagonalization study of bosons on a lattice
with on-site interaction for a range of filling factors including
$\nu=1/2$, $2/3$, $3/4$, and $1$, we find a transition from the
FQHE to a superfluid phase with increasing hopping strength
at a fixed interaction strength. We argue that the superfluid
phase arises when, because of lattice effects, some states of
the LLL become inaccessible. Unlike previous studies in which
superfluidity emerges from a dispersive LLL, we observe that superfluid correlations can emerge even when the lowest single-particle multiplet remains exactly degenerate.
\end{abstract}

\maketitle


\prlheading{Introduction}
There has been much interest in the behavior of bosons in a magnetic
field. The ultracold bosonic atoms are charge neutral and thus do not
couple to an external magnetic field, but they can be subjected to a
synthetic magnetic field, for example by rotating the
system~\cite{Madison00,Cooper01,Cooper05,Cooper08,Fletcher21}.
Theoretical studies have predicted that when a small magnetic field
is applied, the superfluid accommodates it through creation of vortices,
which form a triangular lattice~\cite{Madison00,Cooper01,Cooper08}. However, when the filling factor falls
below approximately $\nu=6$, superfluidity disappears to yield
other states such as crystals and stripes~\cite{Cooper01,Sinova02,Grass18}. An interaction-induced integer quantum Hall effect has also
been predicted for bosonic systems~\cite{Senthil13,Furukawa13,Cooper15}.
At still higher magnetic fields, or lower filling factors, the bosons
are predicted to exhibit FQHE at the bosonic Jain fractions $\nu=p/(mp\pm 1)$
where $p$ is an integer and $m$ an odd integer~\cite{Cooper99,Regnault03,Chang05,Regnault06,Jain89,Jain07}. The physics is analogous
to that for electrons, although FQHE is destabilized beyond some
$p$, and in the limit $p\rightarrow \infty$ with $m=1$, a state close to the bosonic
Moore-Read state is obtained rather than a composite fermion (CF) Fermi sea of fermions
made of a boson bound to a single flux quantum~\cite{Moore91,Cooper01,Chang05,Regnault06,Halperin93}.

An interesting question is whether superfluidity can be
stabilized at low filling factors where FQHE is expected. Recent studies have shown that superfluidity can arise in the LLL
when a dispersion is introduced, allowing bosons to condense at a
momentum-space minimum~\cite{Zeng21,Rosson19,Lu25,Wang25}. Here, we consider bosons on a lattice in a uniform
magnetic field with on-site repulsion $U$.
At fixed $U$, increasing the hopping strength $t$
drives a transition from FQHE, realized as
expected for $U\gg t$, to superfluidity. Increasing $t$ enhances the
lattice-induced splitting of the LLL, thereby progressively restricting the accessible single-particle
Hilbert space of the LLL. This
restriction suppresses FQH correlations involving the entire LLL
and favors superfluidity. Remarkably, the states within this
subspace can remain exactly degenerate, demonstrating that
superfluidity can emerge even in the absence of a dispersive band
minimum.\\


\prlheading{Model and Numerical Method}
\begin{figure*}[!t]
    \centering

    \includegraphics[width=\textwidth]
    {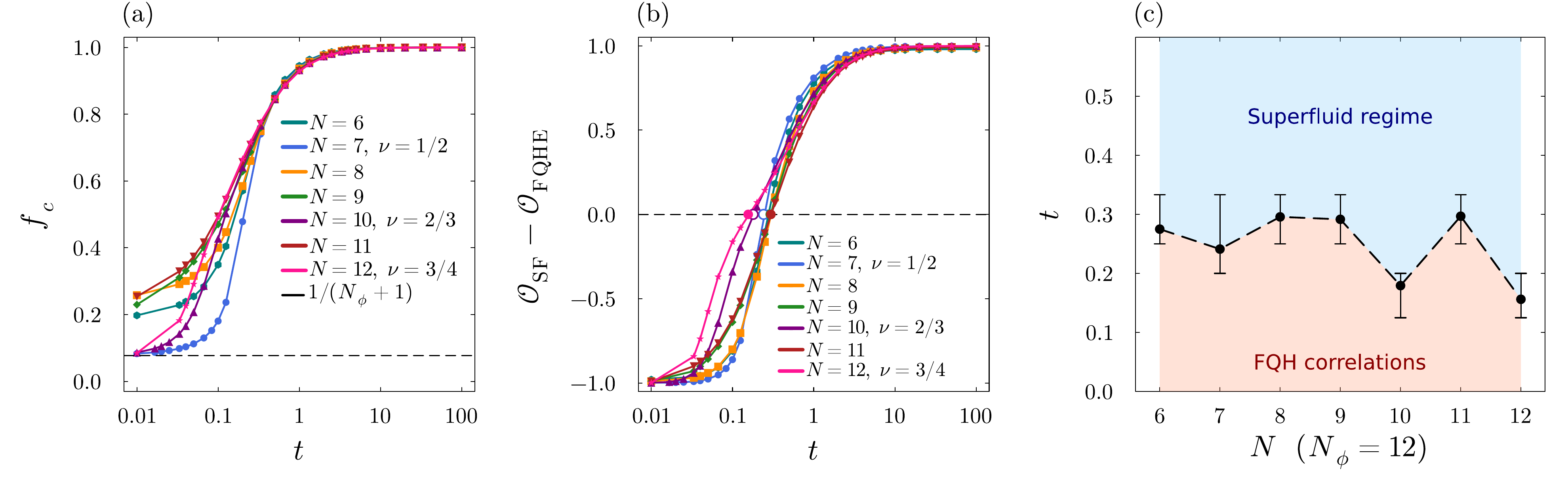}

    \caption{
Filling-factor dependence of the FQH--superfluid
transition at $N_\phi=12$, $n=2$, and $U=1$.
$N=7,10,12$ correspond to $\nu=1/2,2/3,3/4$,
respectively.
(a) Condensate fractions for $N=6$--$12$.
The dashed line denotes the lower bound
$1/(N_\phi+1)$.
(b) Difference between squared overlaps with
the $t=100$(SF) and $0.01$(FQHE) reference states.
(c) Phase diagram from the overlap crossings.
Error bars span successive sampled values of $t$
bracketing each crossing.
The dashed line is a guide to the eye.
}
    \label{fig:filling_phase_diagram}

\end{figure*}
We consider $N$ bosons on a sphere
subjected to a radial magnetic field. Following
Ref.~\cite{Kudo24}, we discretize the sphere by
successively subdividing each face of an icosahedron
into four triangles, obtaining an $n$-icosahedron
after $n$ subdivisions. The resulting lattice contains $10\times4^n+2$ sites
and $20\times4^n$ triangular plaquettes. We consider a Bose-Hubbard Hamiltonian~\cite{Fisher89a,Jaksch98}
\begin{equation}
    H=-t\sum_{\langle ij\rangle}
    (e^{i\alpha_{ij}}b_i^\dagger b_j+\mathrm{H.c.})
    +\frac{U}{2}\sum_i n_i(n_i-1),
    \label{eq:hamiltonian}
\end{equation}
where $b_i^\dagger$ creates a boson at site $i$,
$n_i=b_i^\dagger b_i$, $t$ denotes the nearest-neighbor hopping,
and $U$ is the strength of the on-site repulsion. We take $U$ as
the unit of energy, setting $U=1$, and vary $t$.
The Peierls phases $\alpha_{ij}$ are assigned using the
string gauge~\cite{Wen1990,Hatsugai99,Kudo24}, with flux
$\phi=N_\phi/(20\times4^n)$ through each triangular
plaquette in units of the flux quantum, where the integer
$N_\phi$ denotes the total number of flux quanta piercing
the spherical surface.

In the continuum limit, the LLL is $(N_\phi+1)$-fold
degenerate~\cite{Haldane83,Wu76}. On the lattice, we identify the lowest $N_\phi+1$
single-particle eigenstates $\psi_\alpha(i)$, separated
from higher-energy states by a gap, with the LLL.
Representative calculations presented  in the Supplemental Material~\cite{SM} show that LL mixing
does not qualitatively affect the transition.
We therefore project the Hamiltonian onto the LLL (unless otherwise specified):
\begin{align}
    H_{\mathrm{LLL}}={}&
    \sum_\alpha\epsilon_\alpha c_\alpha^\dagger c_\alpha
    +\frac{U}{2}\sum_{\alpha\beta\gamma\delta}
    V_{\alpha\beta\gamma\delta}
    c_\alpha^\dagger c_\beta^\dagger c_\gamma c_\delta,
    \label{eq:projected_hamiltonian}
\end{align}
where $c_\alpha^\dagger=\sum_i\psi_\alpha(i)b_i^\dagger$,
$V_{\alpha\beta\gamma\delta}
=\sum_i\psi_\alpha^*(i)\psi_\beta^*(i)
\psi_\gamma(i)\psi_\delta(i)$,
and all orbital indices are restricted to the LLL.
We obtain the energy eigenstates using the Lanczos exact
diagonalization method~\cite{Lanczos50} at fixed particle number $N$ and flux $N_\phi$.

To characterize superfluidity, we calculate the one-body
density matrix (OBDM) $\rho_{ij}=\langle b_i^\dagger b_j\rangle$ and its eigenvalues $\lambda_\alpha$ in descending order ($\lambda_1\ge\lambda_2\ge\cdots$).
The condensate fraction is given by $f_c=\lambda_1/N$~\cite{Penrose56,Leggett01}.
We examine off-diagonal
long-range order (ODLRO)~\cite{Yang62} through
$|\rho_{ij}|/\rho_{ii}$ at a fixed reference site $i$
as a function of the geodesic distance
$d_{ij}=R\cos^{-1}(\hat{\mathbf r}_i\cdot\hat{\mathbf r}_j)$,
expressed in units of the magnetic length
$\ell_B=R\sqrt{2/N_\phi}$. Here, $R=1$ is the radius of the sphere and $\hat{\mathbf r}_i$ is the unit vector pointing from its center to site $i$.
The FQH phase is characterized by an absence of ODLRO
in the thermodynamic limit~\cite{Cooper08}. For a rotationally invariant uniform FQH state
confined to the LLL, all $N_\phi+1$ orbitals are
equally occupied, yielding 
$f_c=1/(N_\phi+1)$ for a finite system. We further establish
the FQH nature of the ground states by comparing the
counting of low-energy quasihole states upon increasing
the number of flux quanta with theoretical predictions~\cite{Jain07,ReadRezayi1996,Sreejith2018}
(see Supplemental Material~\cite{SM}). Finally, we track the
evolution of the many-body ground state $|\Psi_0(t)\rangle$
through its squared overlaps with two reference states: $\mathcal{O}_{\mathrm{FQHE}}(t)=|\langle\Psi_0(\mathrm{t_{ref}}=0.01)|\Psi_0(t)\rangle|^2$ and $\mathcal{O}_{\mathrm{SF}}(t)=|\langle\Psi_0(\mathrm{t_{ref}}=100)|\Psi_0(t)\rangle|^2$. As shown below, these reference states are in the FQH ($t=0.01$) and superfluid ($t=100$) regimes, respectively.

ChatGPT (OpenAI) was used to assist with the
implementation of the numerical methods. The authors
independently verified the resulting code and numerical
results.
\\


\prlheading{Phase diagram as a function of $\nu$}
We first investigate the filling-factor dependence of the
transition by fixing $N_\phi=12$ and varying the number
of bosons from $N=6$ to $12$ on the $n=2$ icosahedron,
thereby retaining the same single-particle LLL structure.
This range includes the Laughlin $\nu=1/2$ and Jain $2/3$
and $3/4$ states at $N=7$, $10$, and $12$, respectively,
as determined by the spherical flux-particle relations.

As shown in Fig.~\ref{fig:filling_phase_diagram}(a),
the condensate fractions exhibit nearly identical
behavior at large $t$ but differ substantially
at small $t$. At $\nu=1/2$, $2/3$,
and $3/4$, the condensate fraction approaches the lower bound $1/(N_\phi+1)$, whereas it
remains appreciably larger at the neighboring fillings,
indicating residual superfluid correlations.

We estimate the transition point $t^*$ from
the condition that the squared ground-state overlaps with the large- and small-$t$
reference states at $t=100$ and $0.01$, respectively,
become equal [Fig.~\ref{fig:filling_phase_diagram}(b)].
The resulting phase diagram is shown in
Fig.~\ref{fig:filling_phase_diagram}(c). Surprisingly, the transition occurs at smaller values of $t^*$
at $\nu=1/2$, $2/3$, and $3/4$
than at the neighboring fillings, indicating enhanced
stability of superfluidity at these fractions.

\begin{figure*}[!t]
    \centering


    \newcommand{\compactpanel}[2]{%
        \makebox[0.32\textwidth][l]{%
            \rlap{%
                \raisebox{-\height}{%
                    \includegraphics[width=0.32\textwidth]{#2}%
                }%
            }%
            \raisebox{-3.5mm}[0pt][0pt]{%
                \normalfont #1%
            }%
        }%
    }


    \noindent
    \makebox[0.32\textwidth][c]{$\nu=1/2$}\hfill
    \makebox[0.32\textwidth][c]{$\nu=2/3$}\hfill
    \makebox[0.32\textwidth][c]{$\nu=1$}

    \par\nointerlineskip\vspace{-0.5mm}


    \noindent
    \compactpanel{(a)}
    {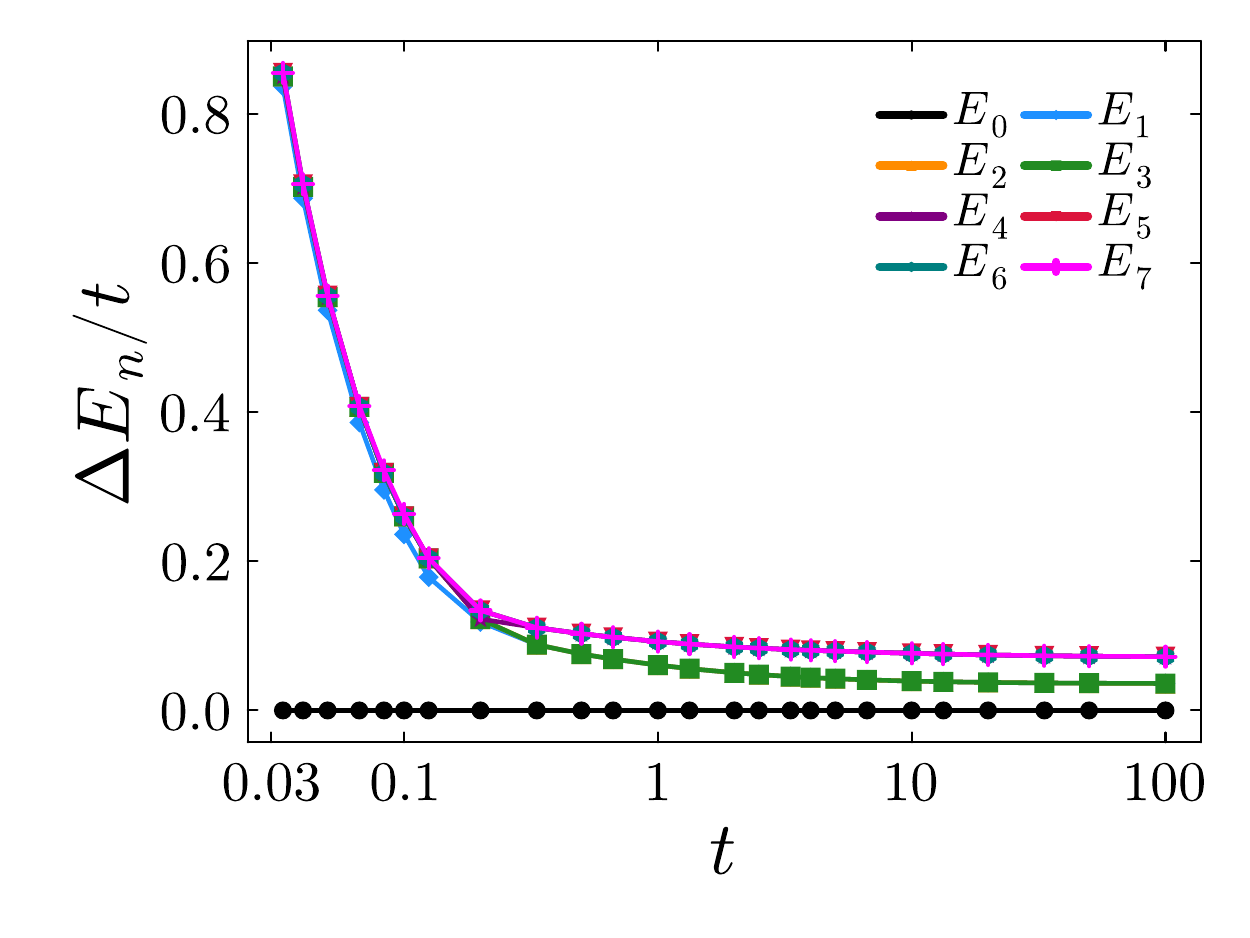}\hfill
    \compactpanel{(b)}
    {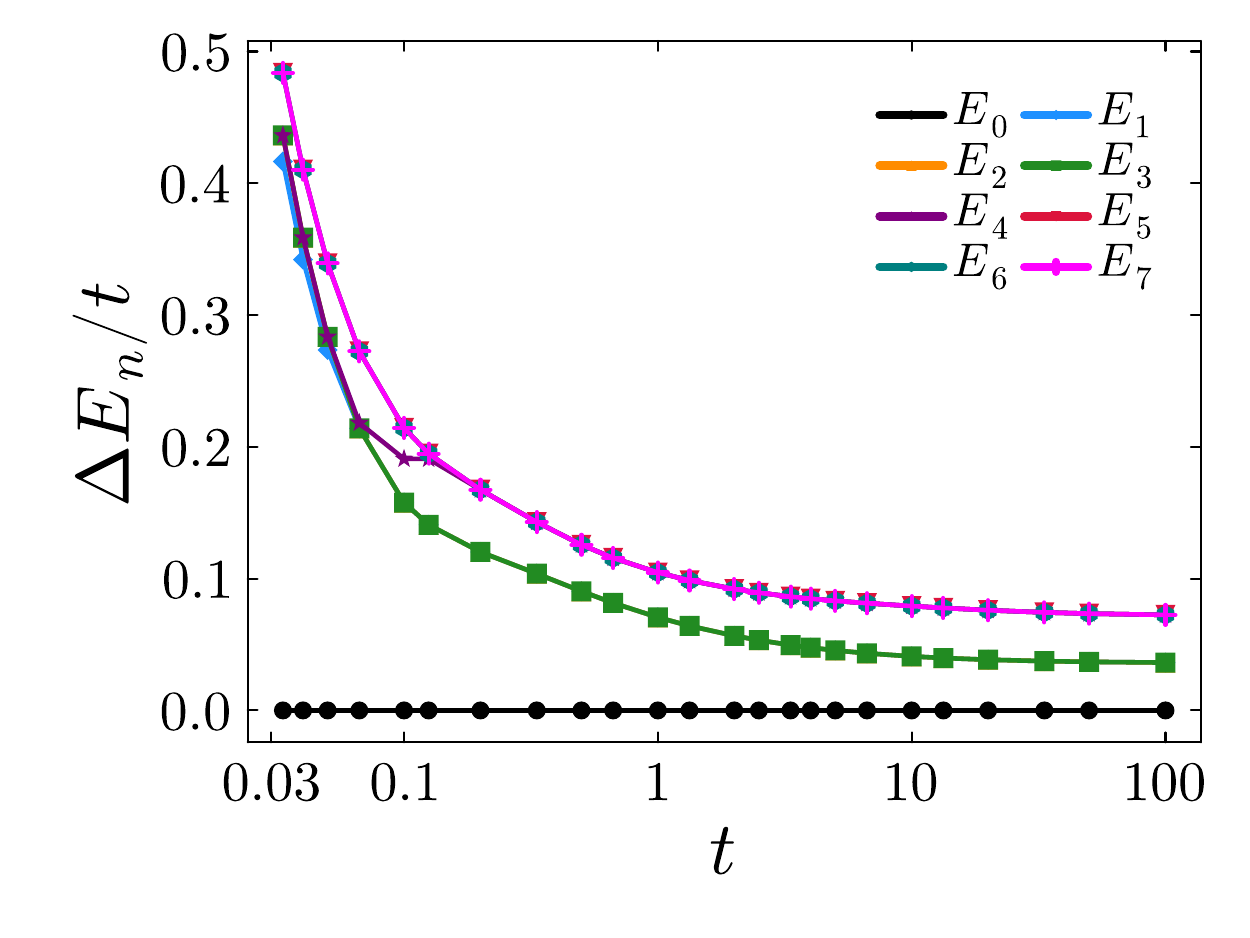}\hfill
    \compactpanel{(c)}
    {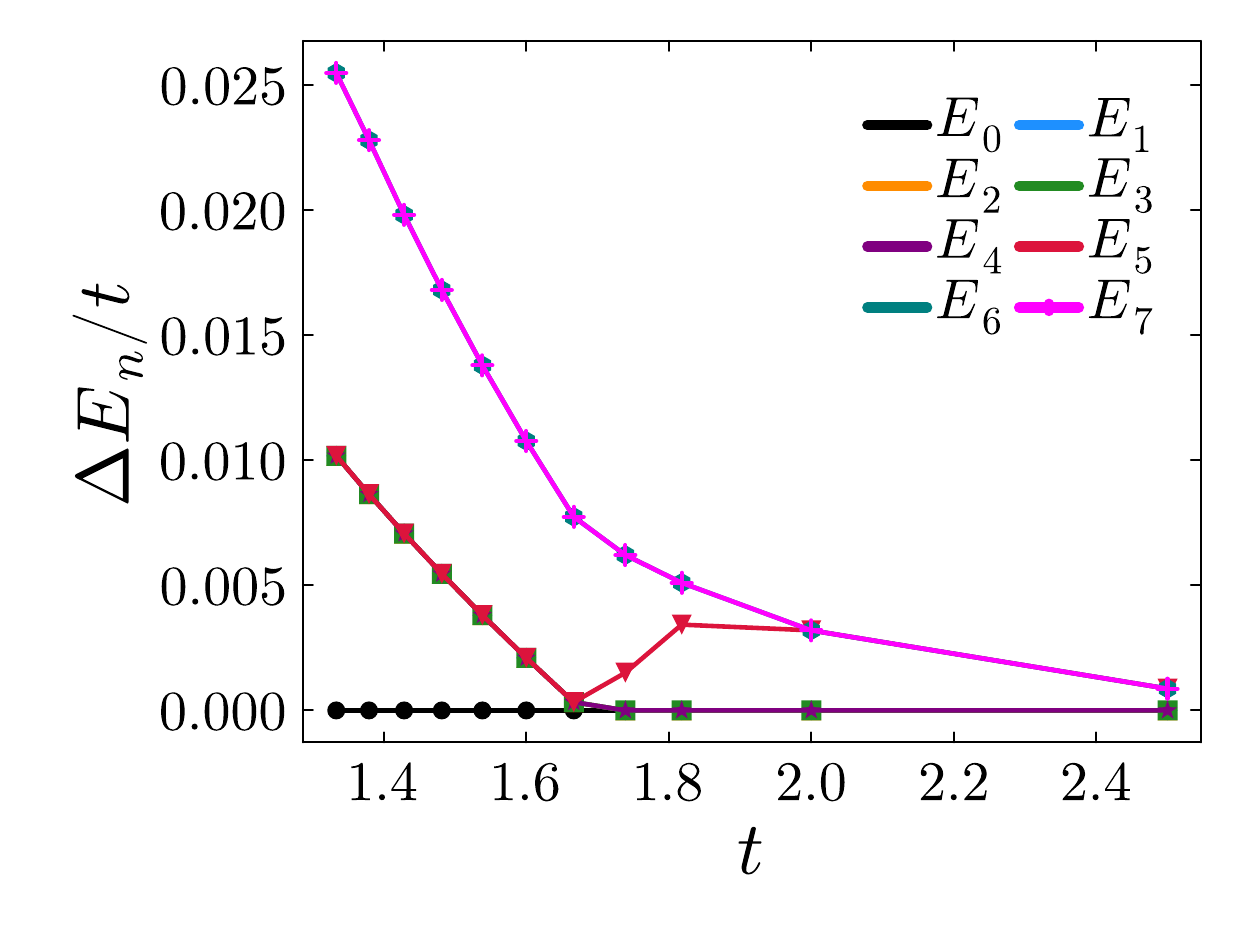}

    \par\nointerlineskip\vspace{-1.5mm}


    \noindent
    \compactpanel{(d)}
    {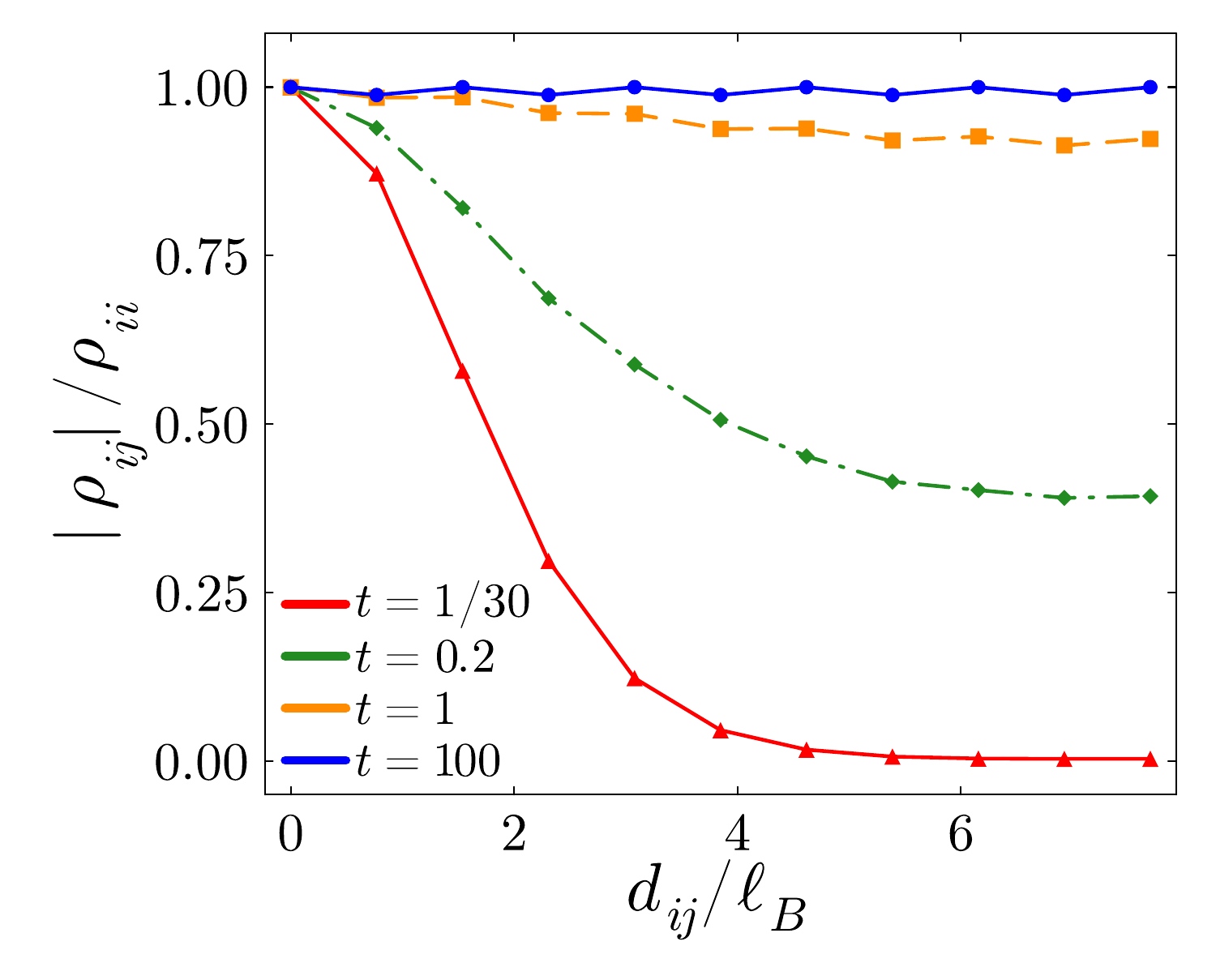}\hfill
    \compactpanel{(e)}
    {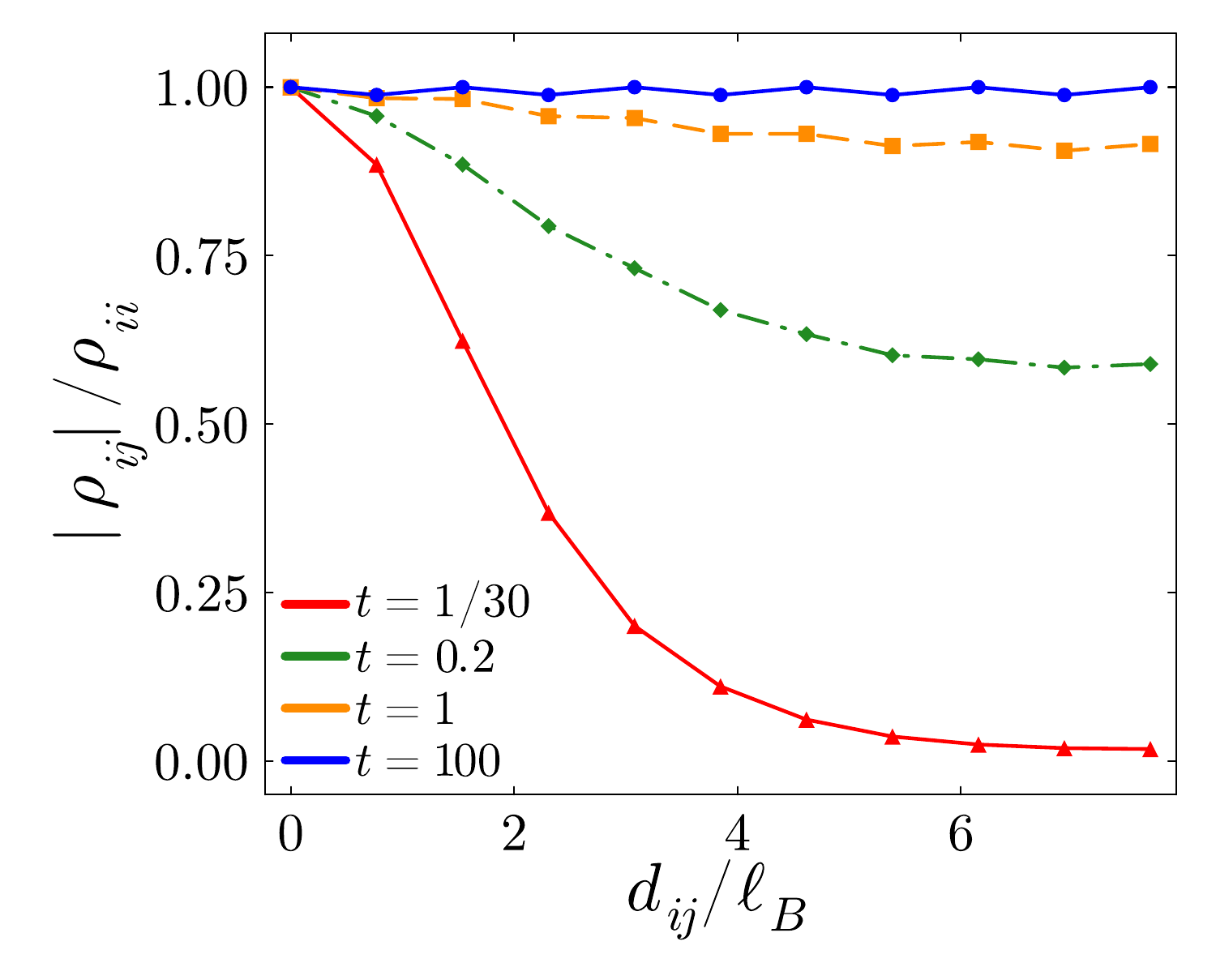}\hfill
    \compactpanel{(f)}
    {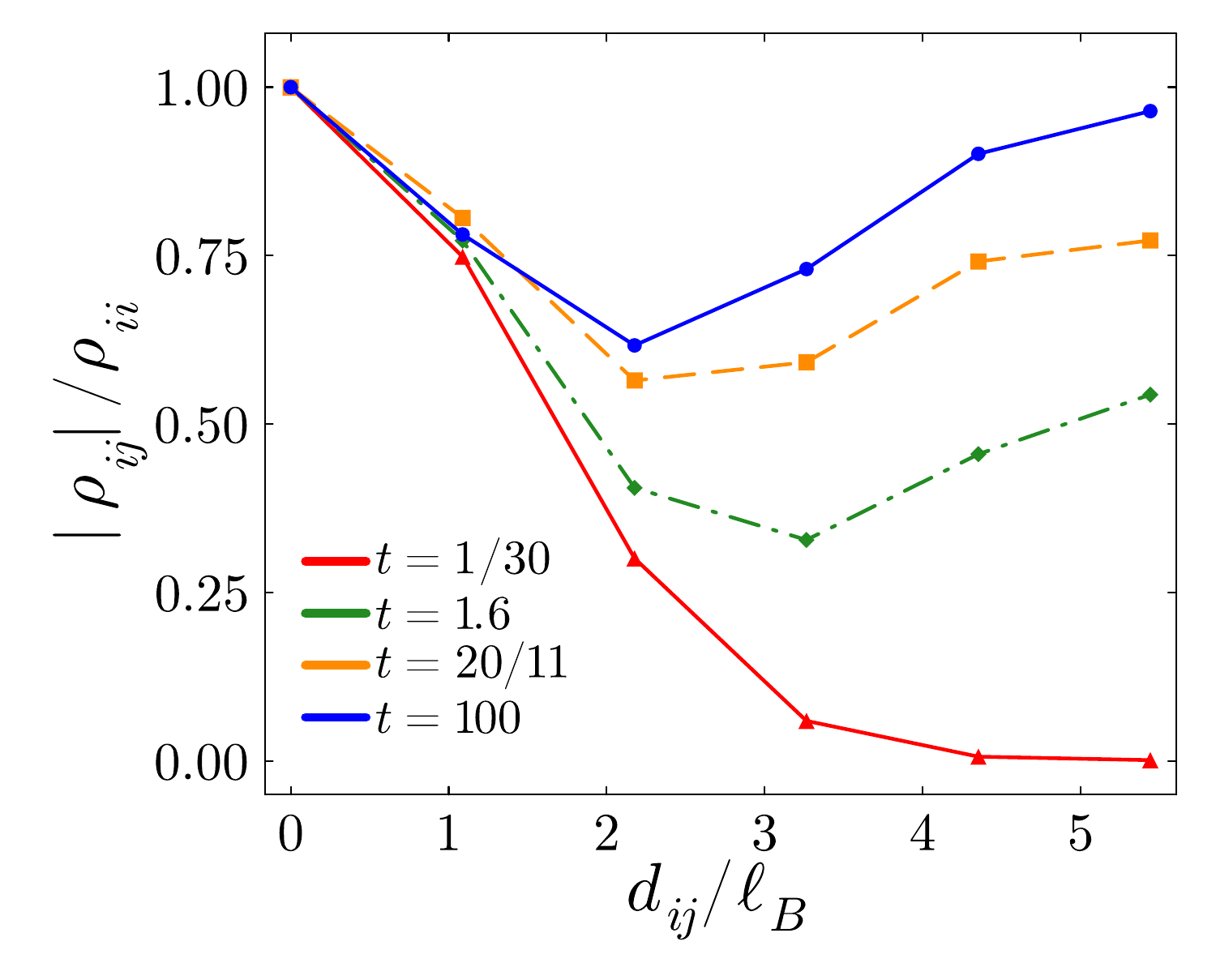}

    \par\nointerlineskip\vspace{-1.5mm}


    \noindent
    \compactpanel{(g)}
    {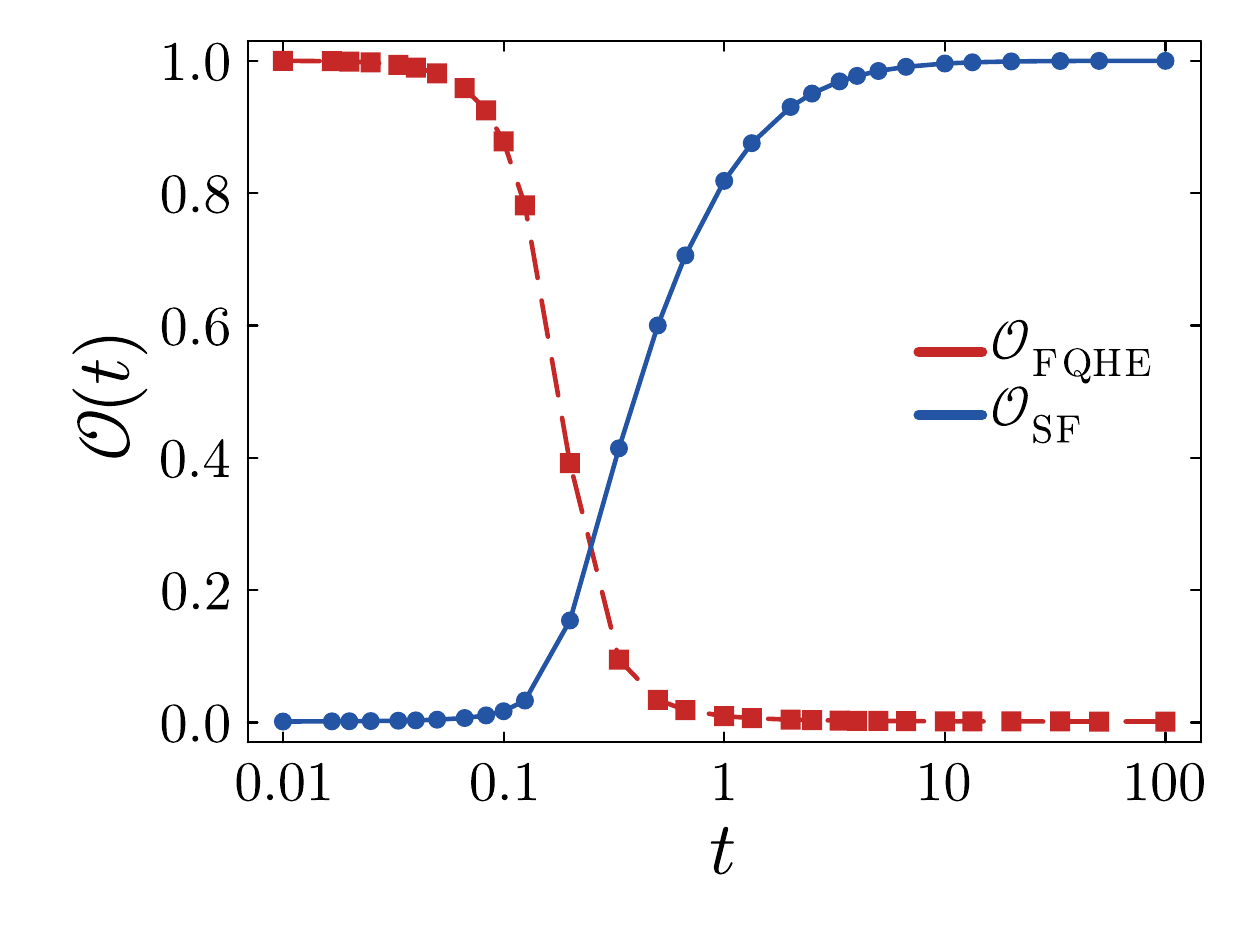}\hfill
    \compactpanel{(h)}
    {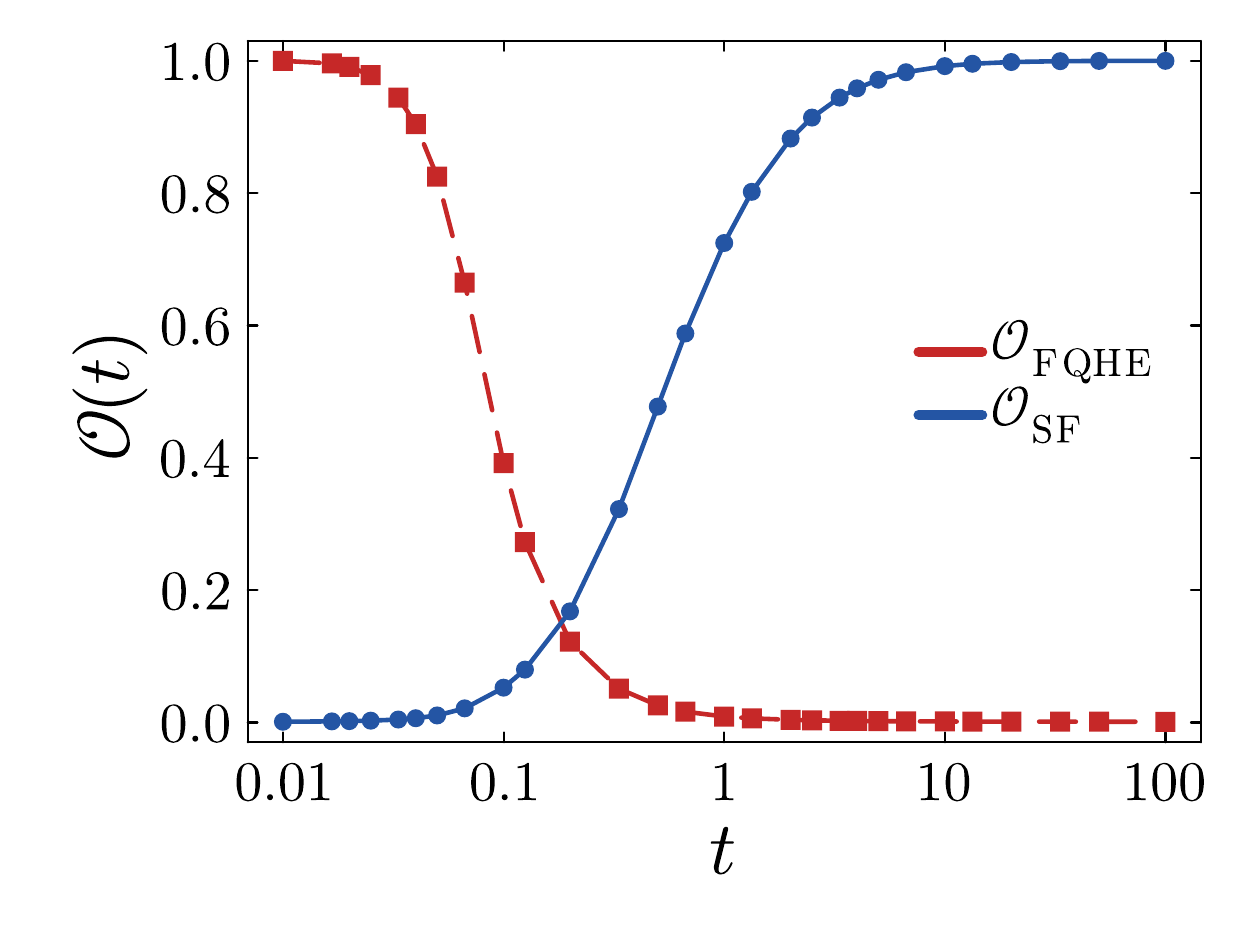}\hfill
    \compactpanel{(i)}
    {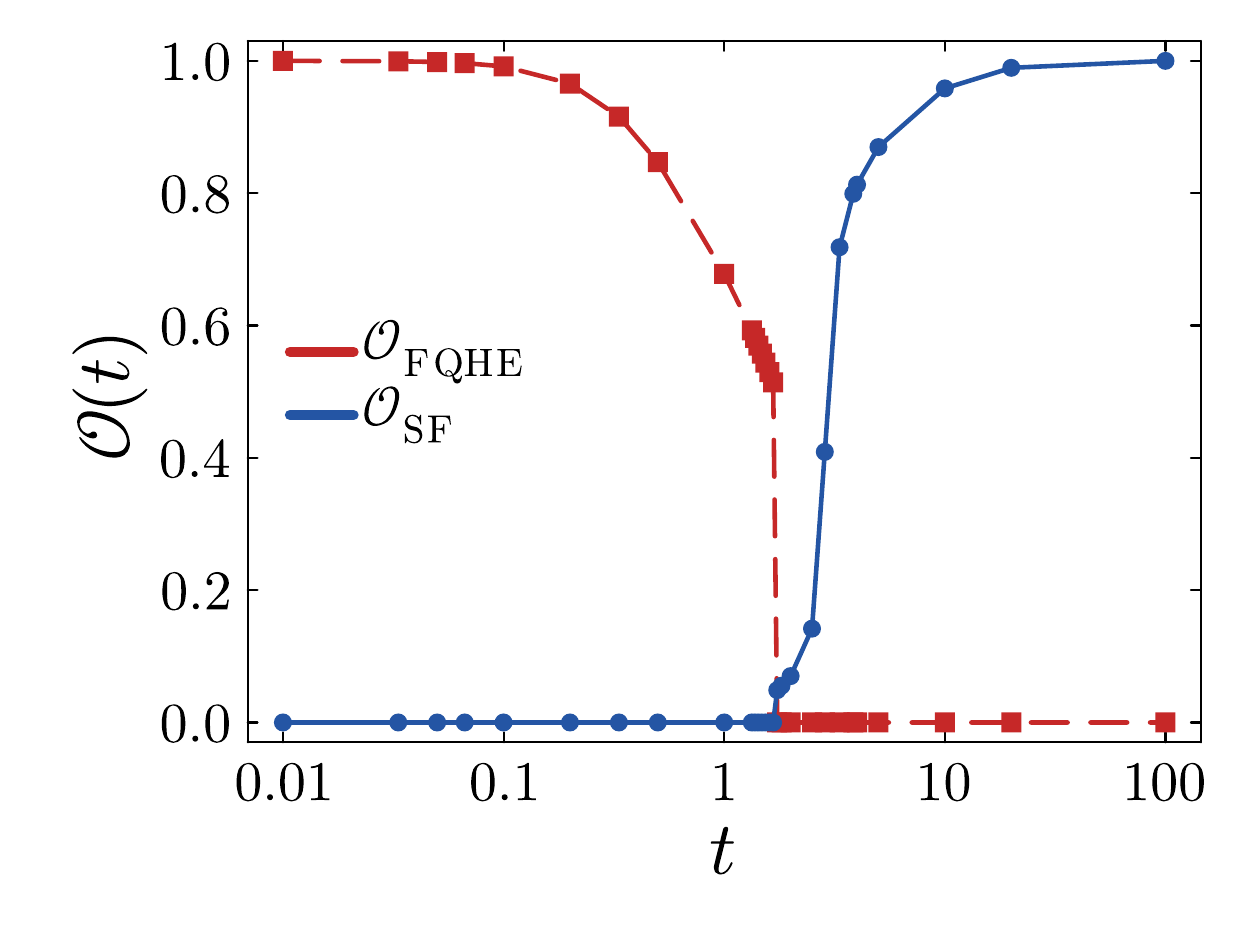}

    \par\vspace{-1.5mm}


    \caption{
(a)--(c) Low-energy spectra,
$\Delta E_n/t=(E_n-E_0)/t$,
(d)--(f) normalized one-particle correlations
$|\rho_{ij}|/\rho_{ii}$ versus $d_{ij}/\ell_B$,
and (g)--(i) squared ground-state overlaps with
the FQH and superfluid reference states.
Here $U=1$ and $(N,N_\phi,n)=(7,12,2)$,
$(10,12,2)$, and $(8,6,1)$ for
$\nu=1/2,2/3$, and $1$, respectively.
Gaussian fits $\exp[-d_{ij}^2/(2\xi^2)]$ at
$t=1/30$ yield $\xi/\ell_B\approx1.5,1.7$,
and $1.4$, respectively.
The overlap crossings in (g),(h) determine the
phase boundary and error bars in Fig.~\ref{fig:filling_phase_diagram}.
The discontinuity in (i) coincides with the
level crossing in (c).
}
    \label{fig:sf_fqh_evolution}

\end{figure*}
\begin{figure*}[!t]
    \centering


    \phasepanel{0.45\textwidth}{(a) $\nu=1: N=8, N_{\phi}=6$}
    {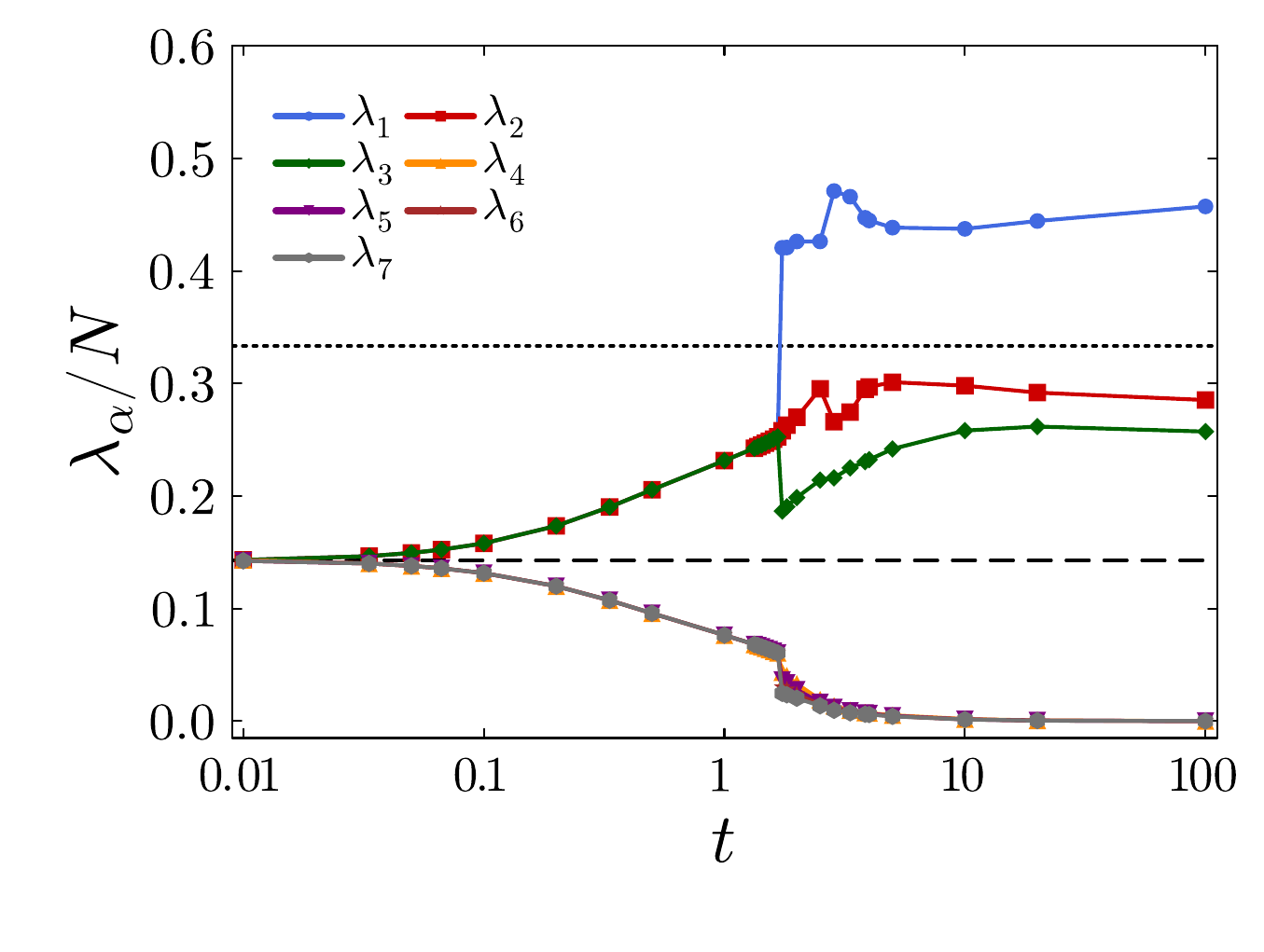}
    \hspace{0.025\textwidth}%
    \phasepanel{0.45\textwidth}{(b) $\nu=1: N=8, N_{\phi}=6$}
    {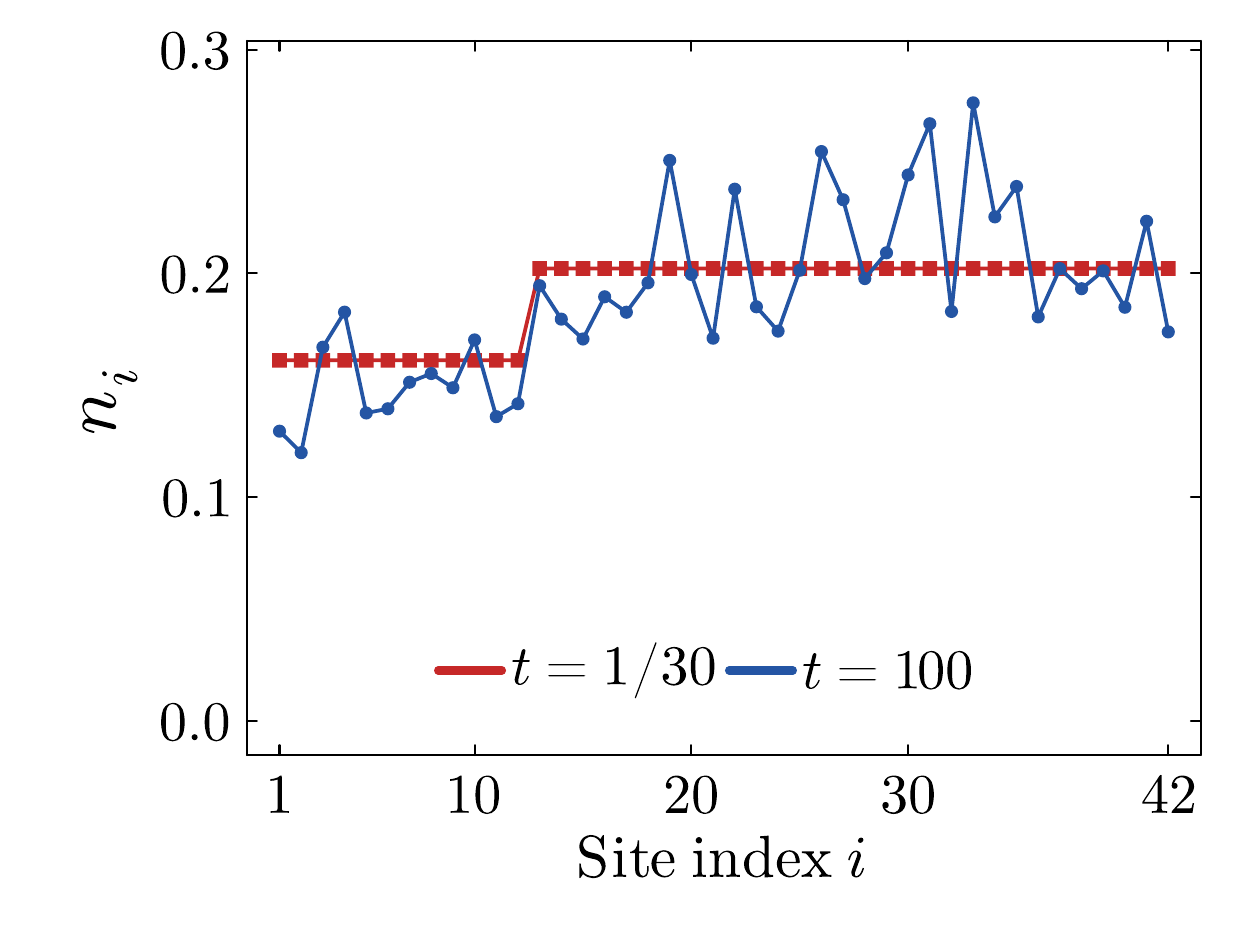}

    \par\nointerlineskip\vspace{0.5mm}


    \phasepanel{0.45\textwidth}{(c) $\nu=1/2,\;2/3,\;3/4$}
    {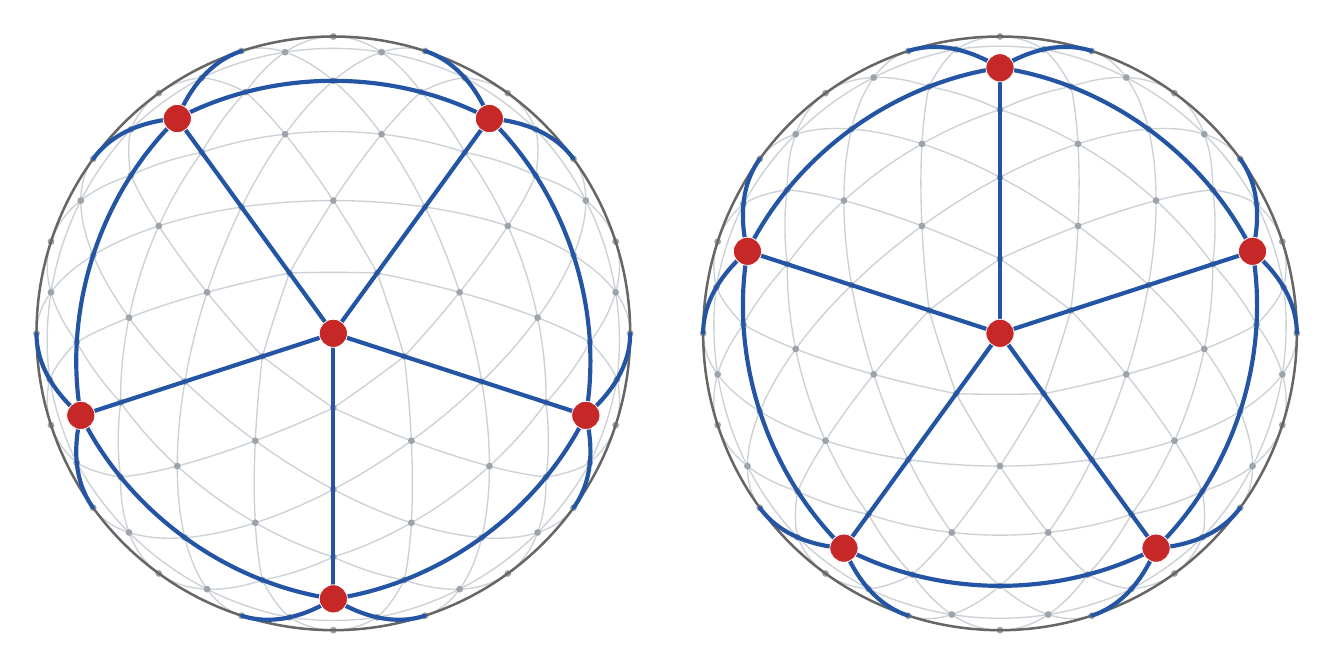}
    \hspace{0.025\textwidth}%
    \phasepanel{0.45\textwidth}{(d) $\nu=1$}
    {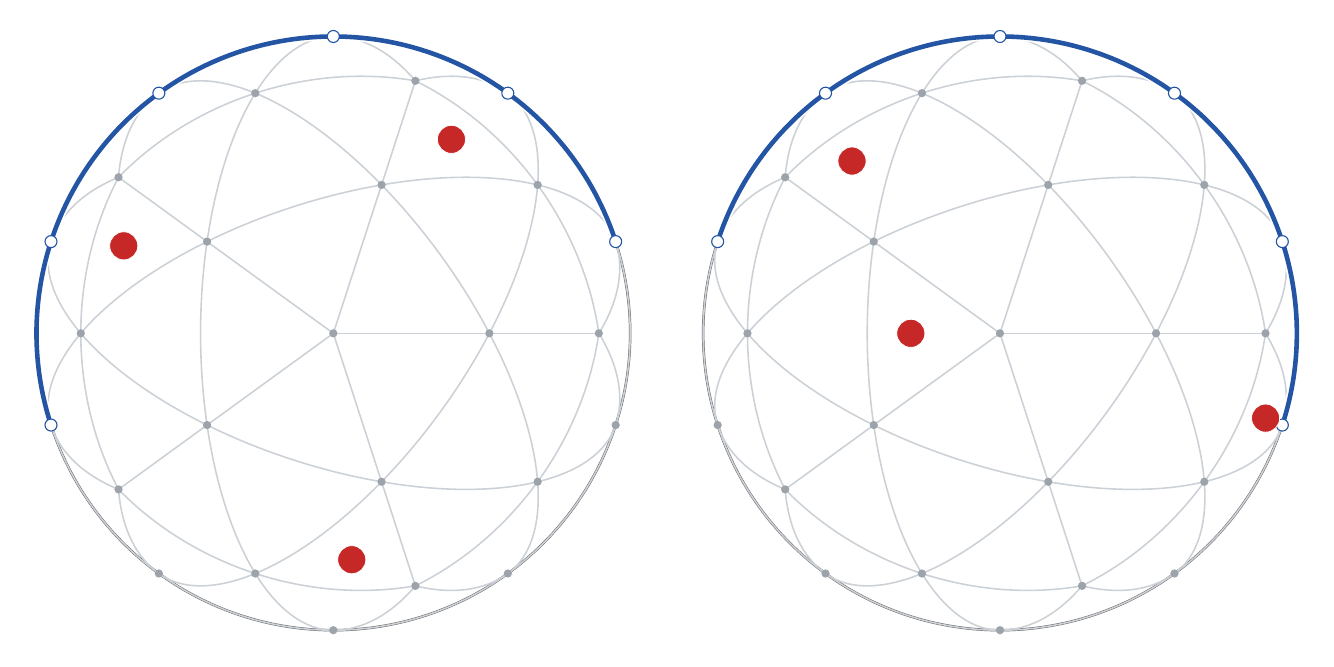}

    \caption{
    (a) Normalized eigenvalues $\lambda_\alpha/N$ of the
    OBDM as a function of $t$ at
    $\nu=1$ and $U=1$. The dashed and dotted horizontal
    lines indicate equal occupation of all seven LLL
    orbitals and of the lowest threefold-degenerate
    multiplet, respectively.
    (b) Site-resolved particle densities at $t=1/30$
    and $100$.
    (c),(d) Vortex configurations at $t=100$, viewed
    from opposite hemispheres. The twelve vortex positions
    in (c) are identical for $\nu=1/2$, $2/3$, and $3/4$,
    coinciding with the vertices of the original
    icosahedron. Red circles denote vortices, while blue
    lines indicate the edges of the original icosahedron
    in (c) and the ODLRO sampling path in (d).
    System parameters for $\nu=1/2$, $2/3$, and $1$
    are as in Fig.~\ref{fig:sf_fqh_evolution}.
    For $\nu=3/4$, $(N,N_\phi,n)=(12,12,2)$.
    }
    \label{fig:additional_diagnostics}

\end{figure*}
\vspace{1.5mm}
\prlheading{Evolution of the many-body ground state}
We examine the evolution of the many-body ground state
with increasing $t$ at $\nu=1/2$, $2/3$, and $1$,
corresponding to $(N,N_\phi)=(7,12)$, $(10,12)$,
and $(8,6)$, respectively. The $\nu=1$ system corresponds to the bosonic Moore--Read state where the CFs
form a p-wave paired state~\cite{Palm2021,Sharma2024}.
The $N_\phi=12$ systems
are particularly transparent because the twelve vortices
form a unique configuration at the vertices of the
original icosahedron. For smaller $N_\phi$, multiple
symmetry-related vortex configurations are possible
(see Supplemental Material~\cite{SM}).
As shown in Figs.~\ref{fig:sf_fqh_evolution}(a)--(c),
the ground state remains nondegenerate for
$\nu=1/2$ and $2/3$. For $\nu=1$, a level crossing
near $t=5/3$ leads from a nondegenerate to a fivefold
degenerate ground state with increasing $t$.
In the latter regime, where we have six vortices, the
many-body ground-state manifold transforms according
to the five-dimensional irreducible representation
$H$ of the icosahedral rotation group, as confirmed
by explicit calculation of the characters of the
many-body rotation operators (see Supplemental
Material~\cite{SM}). For $\nu=1$, the ODLRO and other ground-state diagnostics in the superfluid regime are shown for a representative state within the fivefold degenerate ground-state manifold.

Figures~\ref{fig:sf_fqh_evolution}(d)--(f) show
rapidly decaying one-particle correlations at
$t=1/30$ for all three filling factors.
These correlations are enhanced
with increasing $t$ and remain substantial at
large distances for $t=100$, signaling the emergence
of superfluid correlations.

Figures~\ref{fig:sf_fqh_evolution}(g)--(i) show
the squared ground-state overlaps.
The overlap with the small-$t$ reference state
decreases with increasing $t$, while that
with the large-$t$ reference state increases.
This evolution is smooth for $\nu=1/2$ and $2/3$,
whereas for $\nu=1$ the overlap with the small-$t$
reference state decreases abruptly at the level crossing.

Figure~\ref{fig:additional_diagnostics}(a) shows the
evolution of the normalized eigenvalues of the
OBDM at $\nu=1$.
At small $t$, all seven eigenvalues are nearly equal, close to the equal-occupation value $1/7$ (dashed line).
With increasing $t$, the three largest eigenvalues
increase at the expense of the remaining four,
retaining their respective threefold and fourfold
degeneracies. At the transition point near
$t=5/3$, the three largest eigenvalues abruptly
split, and the largest one exceeds the equal-occupation value $1/3$ (dotted line), indicating preferential occupation of a
natural orbital despite the exact degeneracy of
the lowest single-particle triplet.
The particle density, identical at symmetry-equivalent
sites at small $t$, becomes nonuniform among these
sites at large $t$
[Fig.~\ref{fig:additional_diagnostics}(b)].
At large $t$, the leading natural orbital exhibits
$N_\phi$ vortices, located at the vertices of the
original icosahedron for $\nu=1/2$, $2/3$, and $3/4$,
and within triangular plaquettes for $\nu=1$
[Figs.~\ref{fig:additional_diagnostics}(c),(d)] as confirmed by phase-winding
calculations~\cite{Olsson2003} (see Supplemental Material~\cite{SM}).


\begin{figure*}[!t]
    \centering


    \phasepanel{0.24\textwidth}{(a) $N_\phi=6$}
    {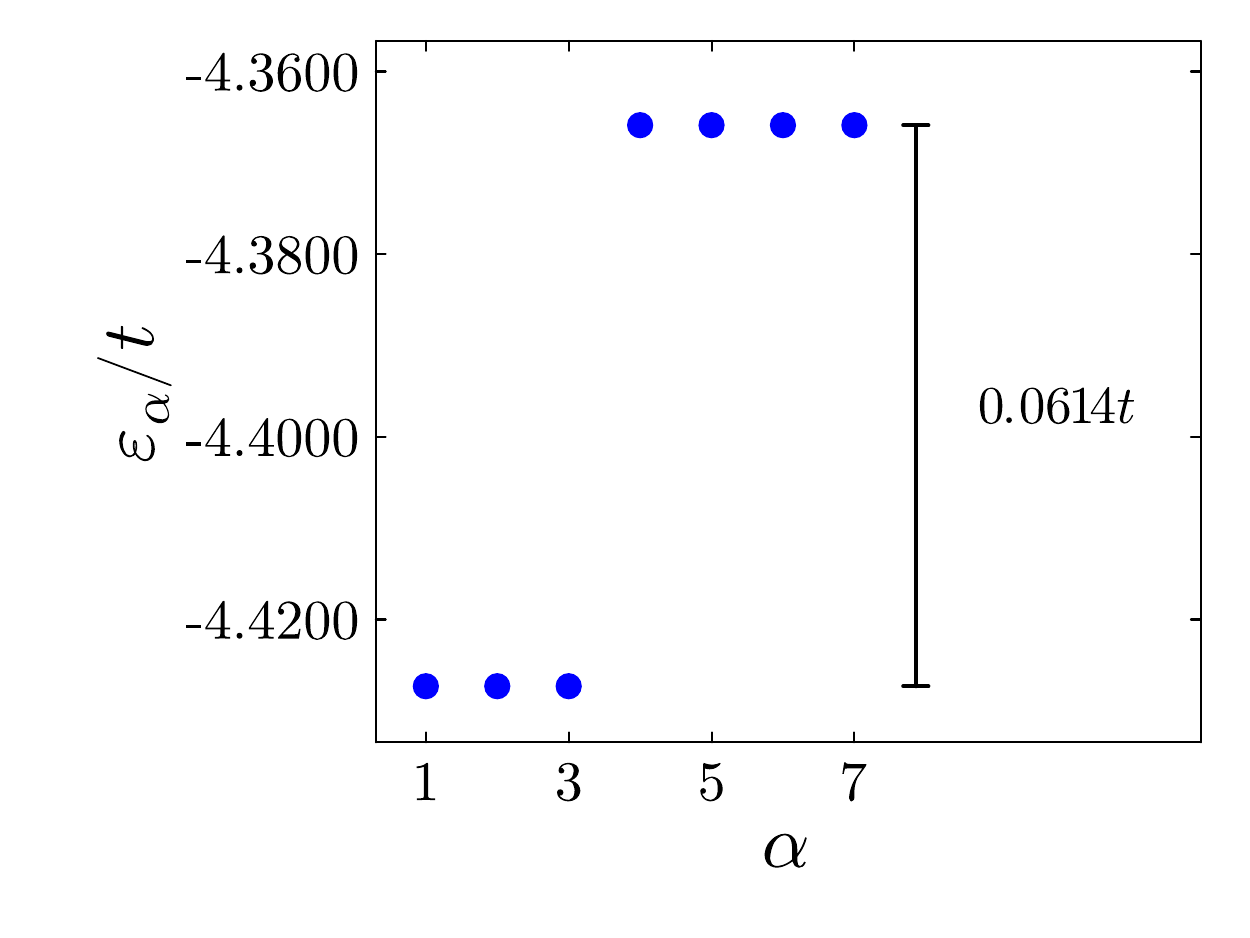}\hfill
    \phasepanel{0.24\textwidth}{(b) $N_\phi=8$}
    {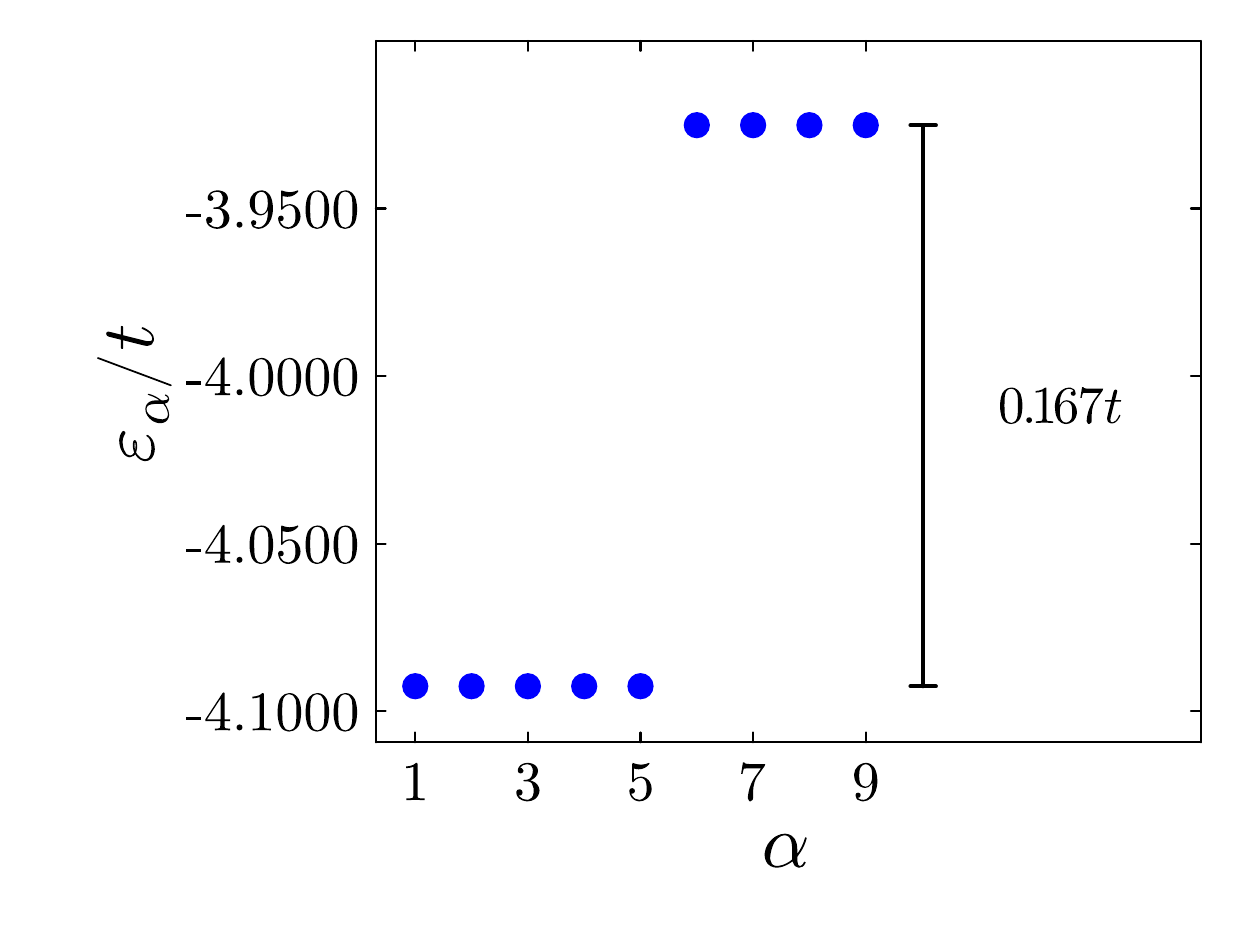}\hfill
    \phasepanel{0.24\textwidth}{(c) $N_\phi=10$}
    {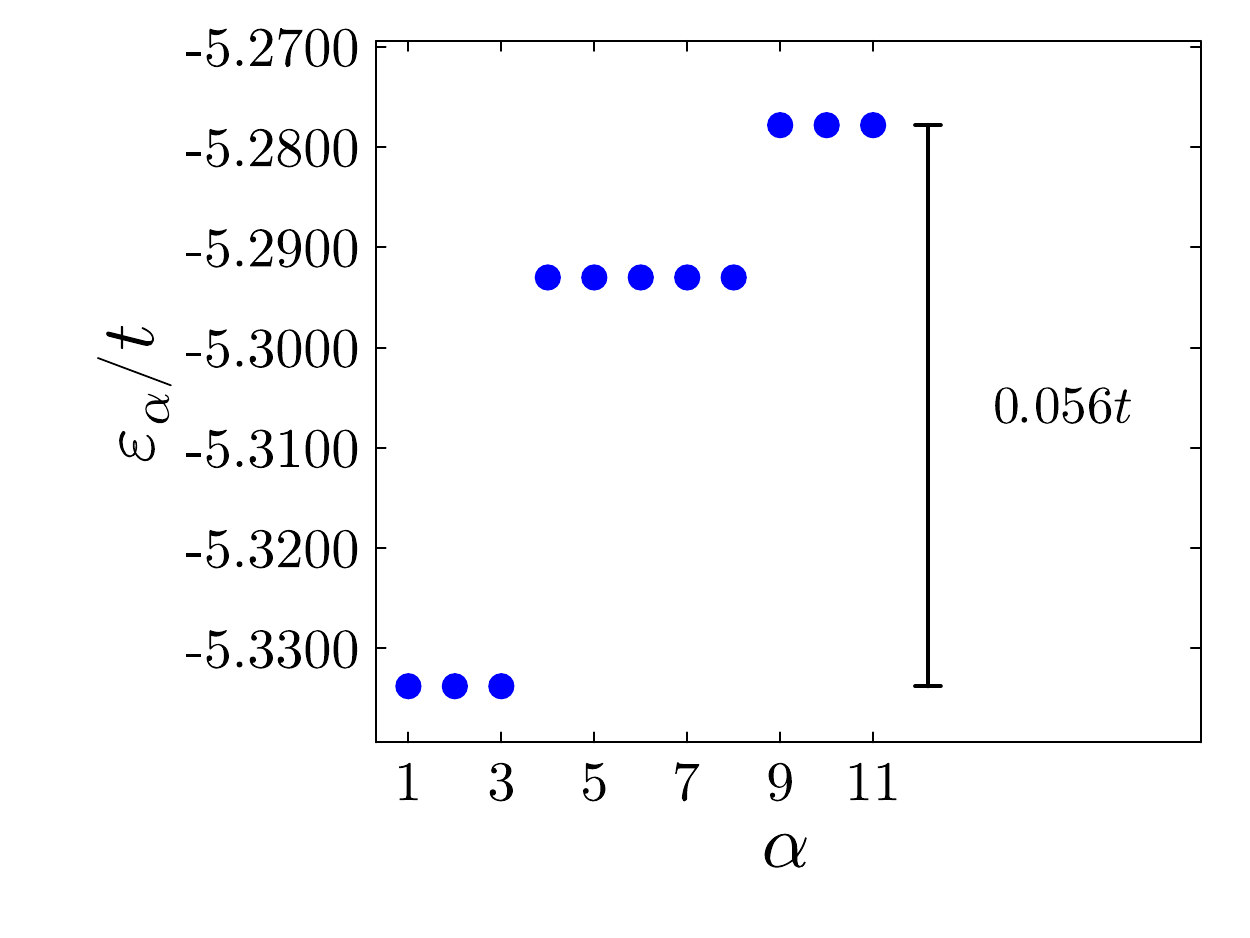}\hfill
    \phasepanel{0.24\textwidth}{(d) $N_\phi=12$}
    {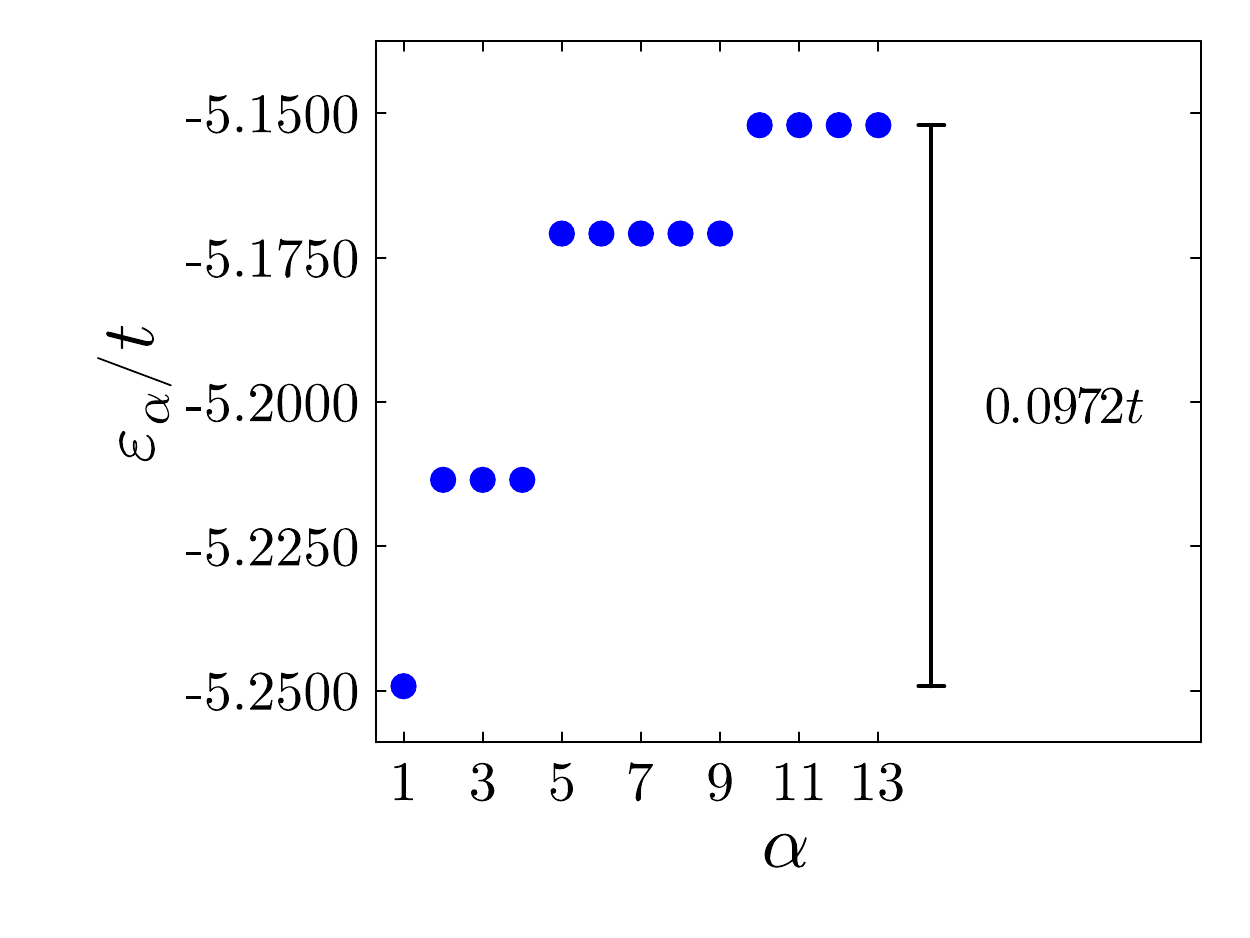}

    \par\nointerlineskip\vspace{0.5mm}


    \phasepanel{0.36\textwidth}{(e) $\nu=1$}
    {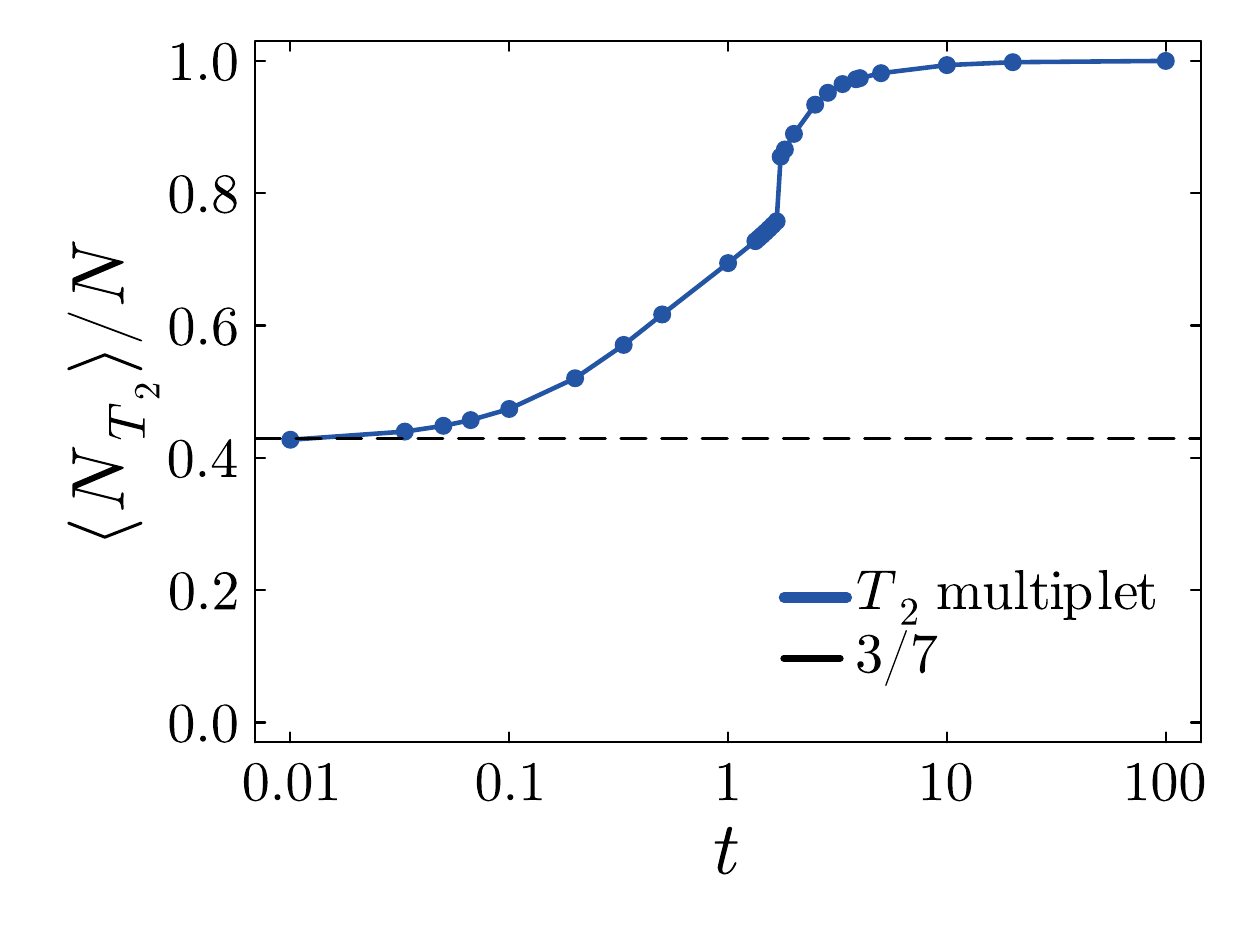}%
    \hspace{0.04\textwidth}%
    \phasepanel{0.36\textwidth}{(f) $t=100$}
    {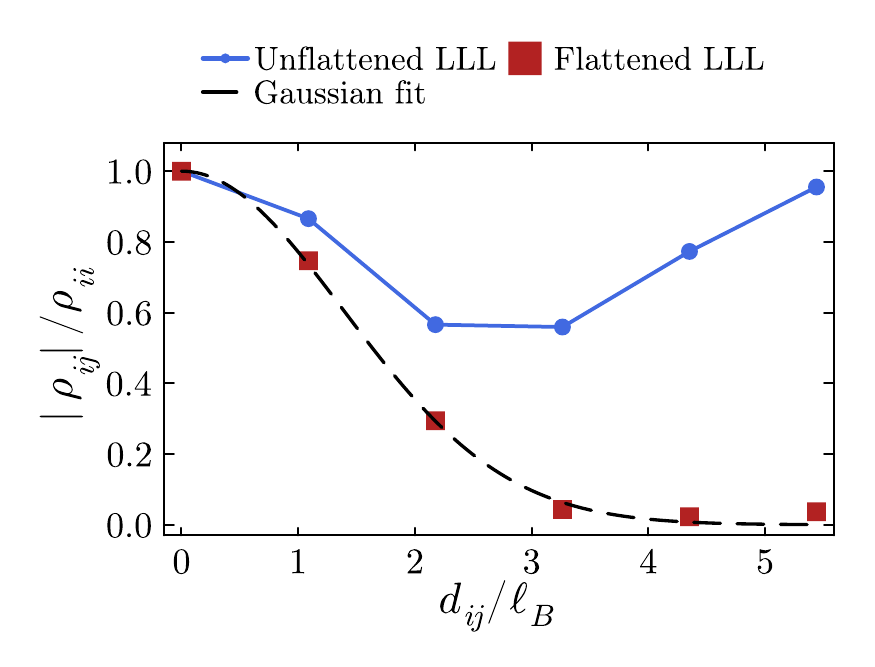}

    \caption{
    (a)--(d) LLL splitting for $n=1$ [(a),(b)]
    and $n=2$ [(c),(d)].
    Vertical bars denote $W_{\mathrm{LLL}}$.
    (e) Occupation fraction of the lowest $T_2$
    triplet at $\nu=1$ with $(N,N_\phi,n)=(8,6,1)$.
    The dashed line denotes uniform LLL occupation
    ($3/7$).
    (f) Normalized one-particle correlations without
    LLL projection for the flattened and unflattened
    LLL at $\nu=2/3$ with $N=N_\phi=6$, $n=1$,
    and $t=100$. The dashed curve is a Gaussian fit
    to the flattened LLL data, yielding
    $\xi\approx1.39\ell_B$.
    In (e),(f), $U=1$.
    }
    \label{fig:origin_superfluid}

\end{figure*}


\prlheading{Origin of the superfluid phase}
To understand the origin of the superfluid states described above,
we examine the single-particle LLL structure.
The icosahedral geometry lifts the $(N_\phi+1)$-fold
degeneracy of the LLL, splitting it into multiplets
corresponding to the irreducible representations of the
icosahedral rotation group (or its double cover for
half-integer angular momenta)~\cite{Oktel12,Altmann94,Fan99b,Harter1989}.
For example, at $N_\phi=6$, the seven-dimensional
angular momentum representation $D^{(3)}$ of $\mathrm{SO}(3)$
decomposes under the icosahedral rotation group $I$ as
$D^{(3)}\downarrow I=T_2\oplus G$, where $T_2$ and $G$
are three- and four-dimensional irreducible representations,
respectively.
Figures~\ref{fig:origin_superfluid}(a)--(d)
show the LLL splitting for different $N_\phi$, with
$W_{\mathrm{LLL}}=\epsilon_{N_\phi+1}-\epsilon_1$.
The LLL bandwidth and the energy separation between
the multiplets increase linearly with the hopping
strength $t$.

At large $t$, bosons predominantly occupy
the lowest-energy multiplet, restricting the accessible
Hilbert space within the LLL and giving rise to
superfluidity. Importantly, a unique single-particle
energy minimum is not necessary for superfluidity.
For $N_\phi=6$, superfluidity emerges within the
threefold-degenerate lowest multiplet
[Fig.~\ref{fig:origin_superfluid}(a)], in contrast to
the nondegenerate lowest orbital for $N_\phi=12$
[Fig.~\ref{fig:origin_superfluid}(d)].
The corresponding real-space vortex configurations
are shown in Figs.~\ref{fig:additional_diagnostics}(d)
and (c), respectively.
At small $t$, the LLL splitting is small relative to
the interaction energy scale, favoring FQH correlations
involving the entire LLL.
This is directly illustrated in
Fig.~\ref{fig:origin_superfluid}(e), where the
occupation fraction of the lowest multiplet,
$\langle N_{T_2}\rangle/N=
N^{-1}\sum_{\alpha=1}^{3}
\langle c_\alpha^\dagger c_\alpha\rangle$,
increases with increasing $t$, reflecting the
redistribution of bosons from the higher-energy
LLL multiplet to the lowest multiplet.

To demonstrate the role of the LLL splitting in
the emergence of superfluidity, we flatten the LLL
by modifying the Hamiltonian as
\begin{equation}
    H_{\mathrm{flat}}=H+
    \sum_{\alpha=1}^{N_\phi+1}
    (\bar{\epsilon}-\epsilon_\alpha)
    c_\alpha^\dagger c_\alpha,
    \label{eq:flattening}
\end{equation}
where $\bar{\epsilon}=(N_\phi+1)^{-1}
\sum_{\alpha=1}^{N_\phi+1}\epsilon_\alpha$.
This restores the LLL degeneracy without modifying
the single-particle eigenstates or the interaction.

Figure~\ref{fig:origin_superfluid}(f) shows that
deep in the superfluid regime ($t=100$),
flattening the LLL restores FQH correlations with
$\xi\approx1.39\ell_B$. The expected ten-state
quasihole counting is recovered upon flattening
but is absent in the unflattened spectrum
(see Supplemental Material~\cite{SM}). This calculation is done without LLL projection.\\

\prlheading{Conclusions}
Increasing the hopping strength $t$ at fixed on-site
repulsion $U$ progressively confines the bosons to a
symmetry-selected subspace of the LLL, favoring
superfluidity over FQH correlations. Restoring the
degeneracy of the entire LLL recovers the FQH state.
Our results demonstrate that superfluidity can emerge
even within an exactly degenerate single-particle
multiplet, without requiring a unique energy minimum.\\
\prlheading{Acknowledgments}
SM was supported in part by the National Science Foundation under Grant No.~DMR-2404619. KK was supported in part by JSPS KAKENHI Grant No.~JP25K17318. We acknowledge Advanced CyberInfrastructure computational resources provided by The Institute for CyberScience at The Pennsylvania State University.\\

\prlheading{Data Availability}
The numerical data and codes supporting the findings
of this study are available from the authors upon
reasonable request.
\bibliography{biblio_bosons}


\clearpage

\begin{bibunit}[apsrev4-2]


\onecolumngrid

\begin{center}

{\large\bfseries
Supplemental Material for ``Fractional quantum Hall
liquid--superfluid transition for bosons in the lowest
Landau level''\par}

\vspace{12pt}

Subhradeep Mahata$^{1}$,
Koji Kudo$^{2}$,
and J. K. Jain\orcidlink{0000-0003-0082-5881}$^{1,3,4}$

\vspace{6pt}

{\small\itshape
$^{1}$Department of Physics, 104 Davey Lab,
The Pennsylvania State University, University Park,
Pennsylvania 16802, USA\\
$^{2}$Department of Physics, Kyushu University,
Fukuoka 819-0395, Japan\\
$^{3}$Center for Theory of Emergent Quantum Matter,
The Pennsylvania State University, University Park,
Pennsylvania 16802, USA\\
$^{4}$Lodha Theoretical Physics Institute,
17th Floor, Lodha NCP Supremus, Wadala (E),
Mumbai 400037, India\par}

\end{center}

\vspace{12pt}

\twocolumngrid


\setcounter{section}{0}
\setcounter{subsection}{0}
\setcounter{equation}{0}
\setcounter{figure}{0}
\setcounter{table}{0}

\setcounter{secnumdepth}{2}


\renewcommand{\theequation}{E\arabic{equation}}
\renewcommand{\thefigure}{S\arabic{figure}}
\renewcommand{\thetable}{T\arabic{table}}
\renewcommand{\thesection}{SM\arabic{section}}
\renewcommand{\thesubsection}{\thesection.\arabic{subsection}}


\renewcommand{\theHfigure}{supp.\arabic{figure}}
\renewcommand{\theHtable}{supp.\arabic{table}}
\renewcommand{\theHequation}{supp.\arabic{equation}}
\renewcommand{\theHsection}{supp.\arabic{section}}
\renewcommand{\theHsubsection}{supp.\arabic{section}.\arabic{subsection}}


\makeatletter
\renewcommand{\@seccntformat}[1]{%
    \csname the#1\endcsname:\quad
}
\makeatother


\renewcommand{\lB}{\ell_B}

\newcommand{\smplaceholder}{%
    \par\noindent\strut\par
    \penalty0\relax
}
\raggedbottom


In this Supplemental Material, we provide additional
details of our numerical methods and present results
supporting the findings of the main text.
Section~\ref{sm:single_particle} presents the
single-particle spectra on the icosahedral lattice and
identifies the lowest Landau level (LLL).
In Sec.~\ref{sm:obdm}, we describe the calculation of
the one-body density matrix from the many-body
ground-state wave function.
Section~\ref{sm:quasihole} provides further evidence
for the identification of the fractional quantum Hall
(FQH) states.
In Sec.~\ref{sm:llmixing}, we show that
Landau-level mixing has a minimal effect on the FQHE--superfluid transition
through calculations without LLL projection.
Finally, in Sec.~\ref{sm:vortices}, we describe the
identification of vortices in the superfluid phase and
investigate the relationship between symmetry-related
vortex configurations and the degeneracy of the
many-body ground state.

\section{Single-particle spectra on the
\texorpdfstring{$n$}{n}-icosahedron}
\label{sm:single_particle}
\begin{figure*}[t]
    \centering
    \includegraphics[width=0.8\textwidth]
    {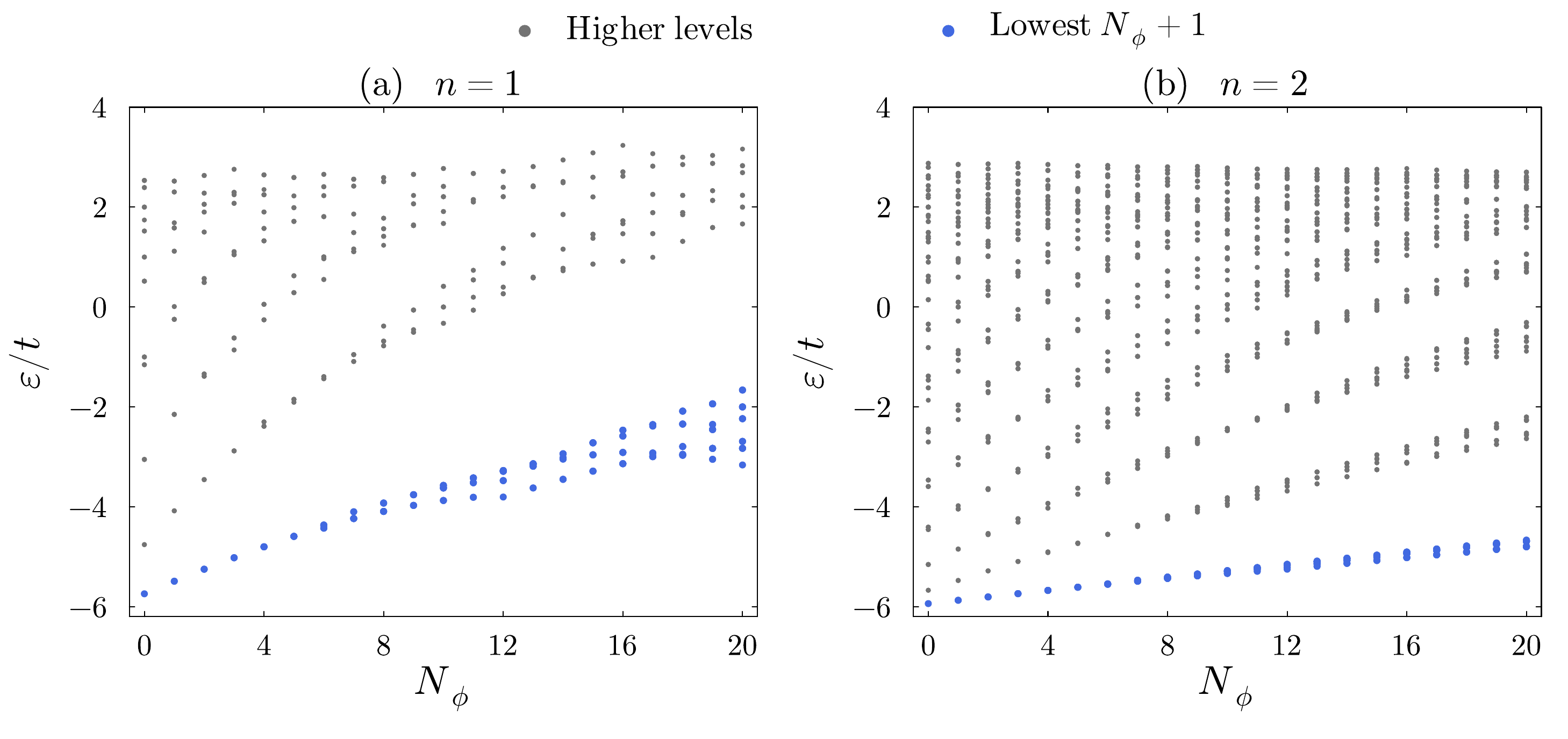}
    \caption{
    Single-particle spectra as a function of
    $N_\phi$ for (a) the $1$-icosahedron
    ($N_s=42$) and (b) the $2$-icosahedron
    ($N_s=162$), where $N_s$ is the number of sites. The lowest $N_\phi+1$
    single-particle states are shown in blue
    and the higher-energy states in gray.
    }
    \label{sm:fig_sp_spectrum}
\end{figure*}

In the continuum limit, the lowest Landau level (LLL)
on a sphere threaded by $N_\phi$ magnetic flux
quanta is $(N_\phi+1)$-fold
degenerate~\cite{Haldane83,Wu76}.
Figure~\ref{sm:fig_sp_spectrum} shows the
single-particle spectra obtained by diagonalizing
the hopping Hamiltonian on the $1$- and
$2$-icosahedra. For the flux values considered
in our calculations, the lowest
$N_\phi+1$ single-particle states are separated
from the higher-energy states by a gap.
We identify these states with the LLL.
The lattice discretization of the sphere can partially lift
the degeneracy of the LLL, giving rise to a
finite bandwidth.
\section{Calculation of the one-body density matrix}
\label{sm:obdm}
The one-body density matrix (OBDM) is defined as
\begin{equation}
    \rho_{ij}=\langle\Psi_0|b_i^\dagger b_j|\Psi_0\rangle,
    \label{sm:eq_obdm}
\end{equation}
where $b_i^\dagger$ ($b_i$) creates (annihilates) a boson
at site $i$, and $|\Psi_0\rangle$ is the normalized
many-body ground state. For a system of $N$ bosons
on $N_s$ lattice sites, we work in the occupation-number
basis $|\mathbf{n}\rangle=|n_1,n_2,\ldots,n_{N_s}\rangle$,
where $n_i$ denotes the number of bosons at site $i$
and $\sum_i n_i=N$. The dimension of the $N$-particle
Hilbert space is
\begin{equation}
    \mathcal{D}_N=\binom{N_s+N-1}{N}.
\end{equation}
We obtain the ground state by Lanczos diagonalization
of the many-body Hamiltonian in this basis and write
\begin{equation}
    |\Psi_0\rangle
    =\sum_{\mathbf{n}} C_{\mathbf{n}}|\mathbf{n}\rangle,
    \label{sm:eq_gs_expansion}
\end{equation}
where $C_{\mathbf{n}}=\langle\mathbf{n}|\Psi_0\rangle$
is a complex coefficient.

To evaluate the OBDM, we first construct the $N_s$
states $b_j|\Psi_0\rangle$, each obtained by removing
a boson from site $j$ of the ground state.
Since these states belong to the $(N-1)$-particle
Hilbert space, we can write
\begin{equation}
    b_j|\Psi_0\rangle
    =\sum_{\mathbf{m}} B_{\mathbf{m},j}
    |\mathbf{m}\rangle,
    \label{sm:eq_annihilated_state}
\end{equation}
where $\mathbf{m}=(m_1,m_2,\ldots,m_{N_s})$ denotes
an occupation-number configuration satisfying
$\sum_i m_i=N-1$. The coefficients
$B_{\mathbf{m},j}$ form a
$\mathcal{D}_{N-1}\times N_s$ matrix $B$, with
each column corresponding to a different site $j$.
Using the action of the bosonic annihilation operator
on an occupation-number state, we obtain
\begin{equation}
    B_{\mathbf{m},j}
    =\sqrt{m_j+1}\,C_{\mathbf{m}+\mathbf{e}_j},
    \label{sm:eq_B_matrix}
\end{equation}
where $\mathbf{e}_j$ is the unit vector in
occupation-number space with its $j$th component
equal to unity. Here, $\mathbf{m}+\mathbf{e}_j$
is the original $N$-particle configuration from
which the configuration $\mathbf{m}$ is obtained
by removing a boson at site $j$.

The matrix element $\rho_{ij}$ is simply the overlap
between the two states $b_i|\Psi_0\rangle$ and
$b_j|\Psi_0\rangle$. We thus have
\begin{equation}
    \rho_{ij}
    =\sum_{\mathbf{m}} B_{\mathbf{m},i}^*
    B_{\mathbf{m},j},
\end{equation}
or, in matrix form,
\begin{equation}
    \rho=B^\dagger B.
    \label{sm:eq_obdm_matrix}
\end{equation}
This allows us to calculate the entire OBDM through
a single matrix multiplication, without explicitly
constructing the operators $b_i^\dagger b_j$ in
the $N$-particle Hilbert space.

For larger systems, where storing the matrix $B$
requires substantial memory, we instead calculate
the elements of the OBDM directly from the
ground-state coefficients as
\begin{equation}
\begin{split}
    \rho_{ij}
    =\sum_{\mathbf{n}:n_j>0}
    &C_{\mathbf{n}+\mathbf{e}_i-\mathbf{e}_j}^*
    C_{\mathbf{n}} \\
    &\times\sqrt{n_j(n_i+1-\delta_{ij})},
\end{split}
    \label{sm:eq_obdm_direct}
\end{equation}
where $\delta_{ij}$ is the Kronecker delta.
Here, $\mathbf{n}+\mathbf{e}_i-\mathbf{e}_j$
denotes the configuration obtained by transferring
a boson from site $j$ to site $i$. This procedure
reduces the memory requirement at the expense of
additional computational time.

The OBDM is Hermitian and positive semidefinite.
Its eigenvalues $\lambda_\alpha$, referred to as
the natural occupation numbers, satisfy
\begin{equation}
    \sum_{\alpha=1}^{N_s}\lambda_\alpha
    =\mathrm{Tr}\,\rho=N,
\end{equation}
which provides a consistency check on our numerical
calculations.

\section{Identification of fractional quantum Hall states}
\label{sm:quasihole}
\subsection{Quasihole Counting}
\label{sm:quasihole_counting}

\begin{figure*}[!t]
    \centering

    \newcommand{\qhpanel}[3]{%
        \makebox[#1][l]{%
            \rlap{%
                \raisebox{-\height}{%
                    \includegraphics[width=#1]{#3}%
                }%
            }%
            \raisebox{-3.5mm}[0pt][0pt]{%
                \normalfont #2%
            }%
        }%
    }


    \noindent
    \qhpanel{0.32\textwidth}{(a)}
    {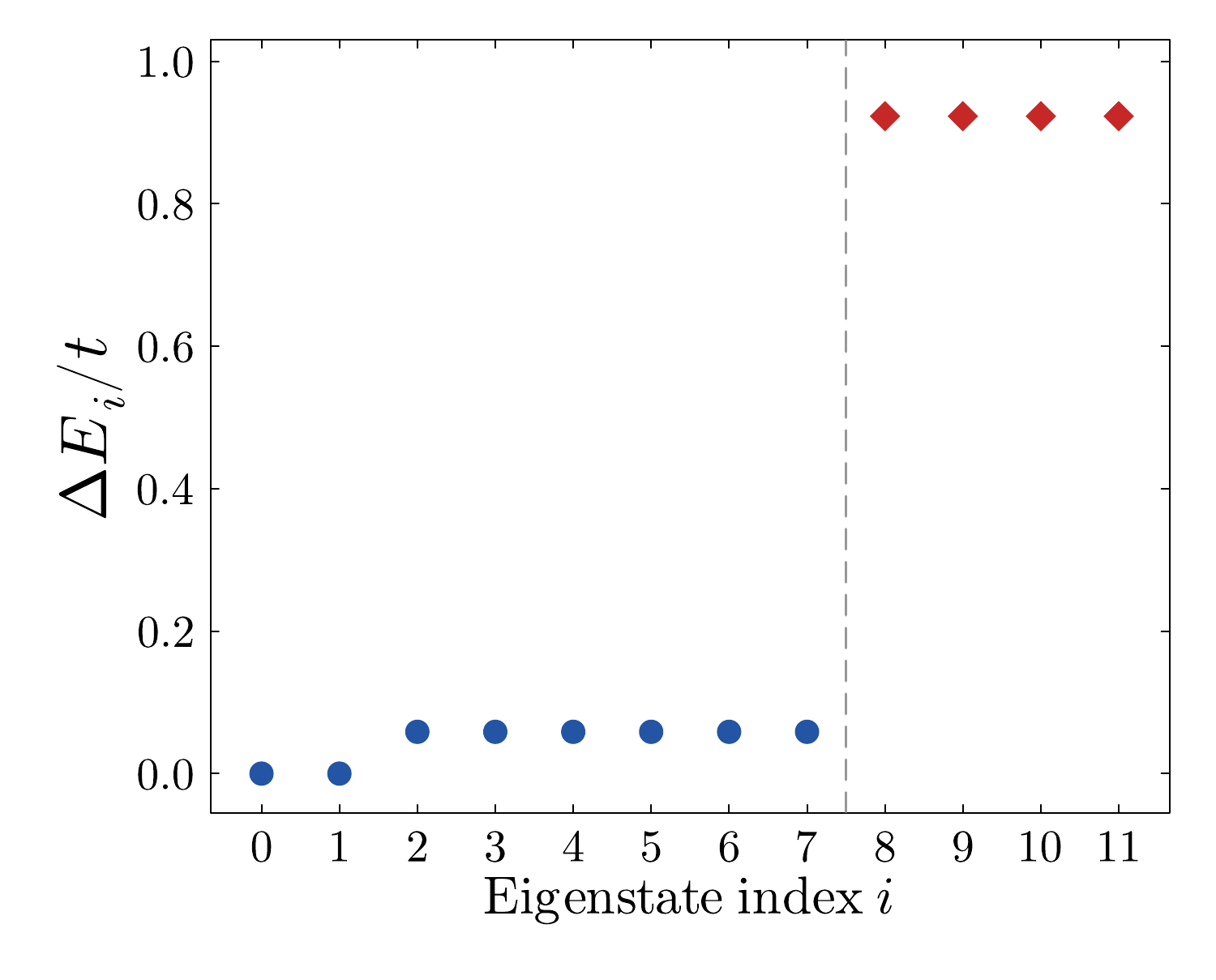}\hfill
    \qhpanel{0.32\textwidth}{(b)}
    {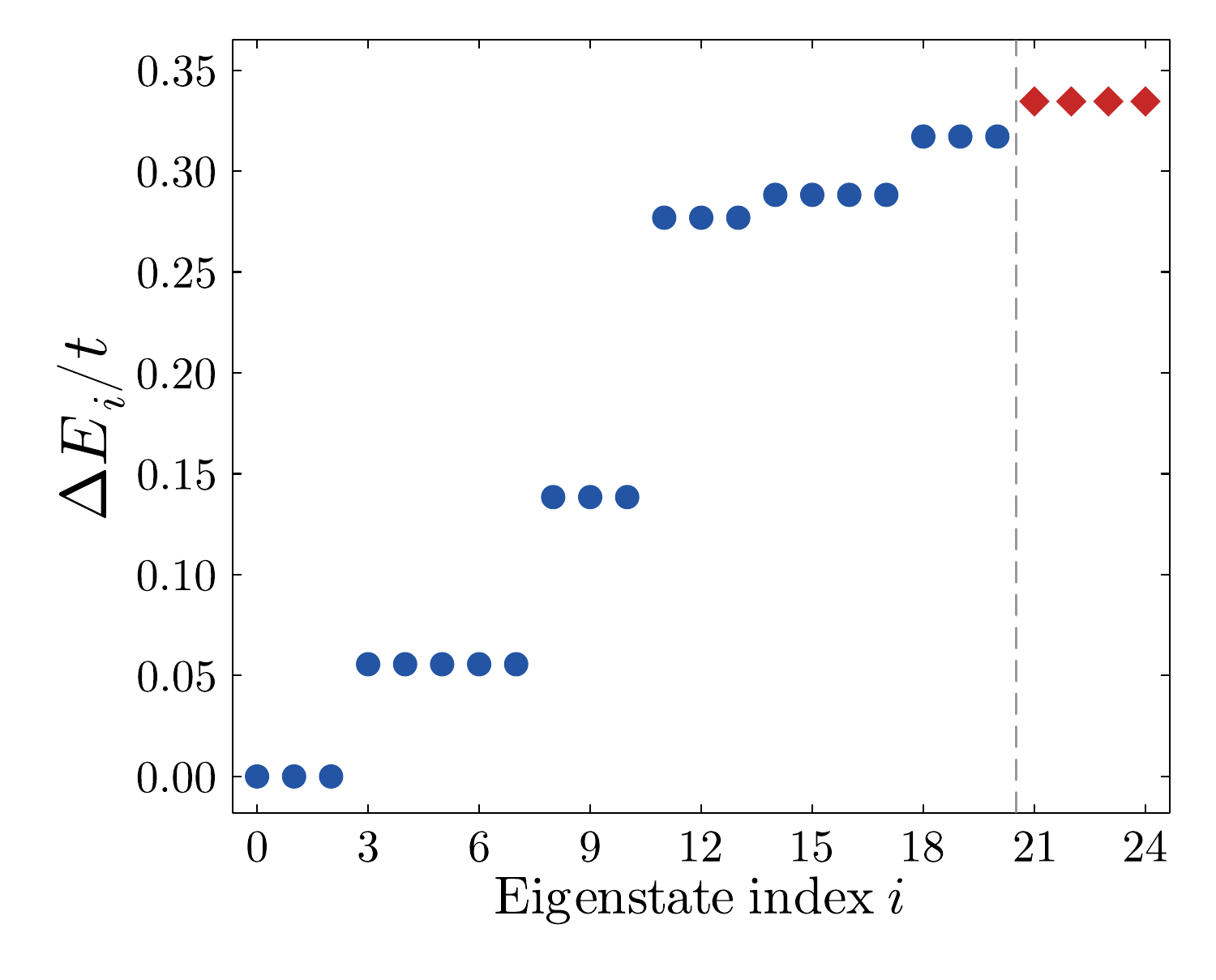}\hfill
    \qhpanel{0.32\textwidth}{(c)}
    {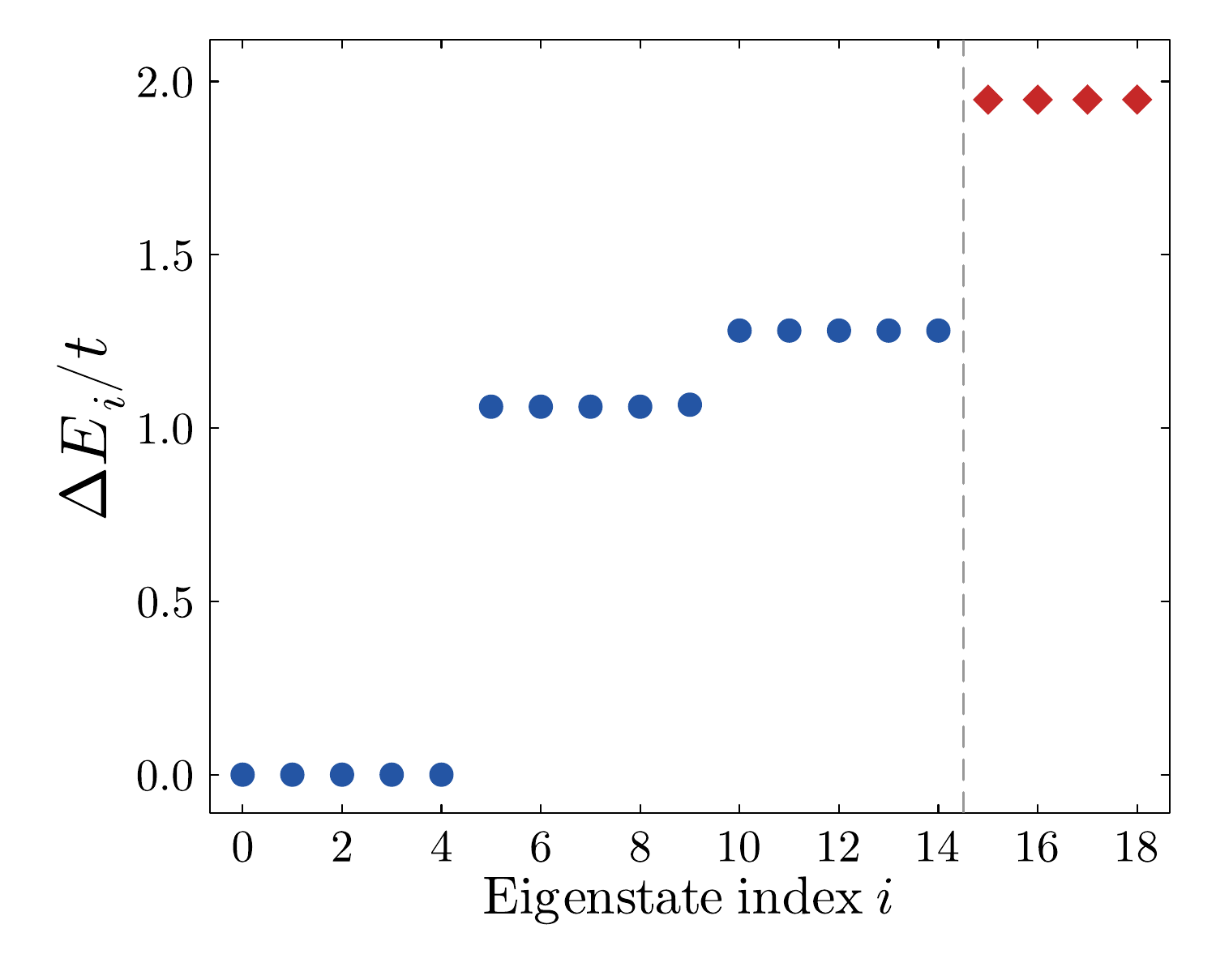}

    \par\nointerlineskip\vspace{1.5mm}


    \qhpanel{0.32\textwidth}{(d)}
    {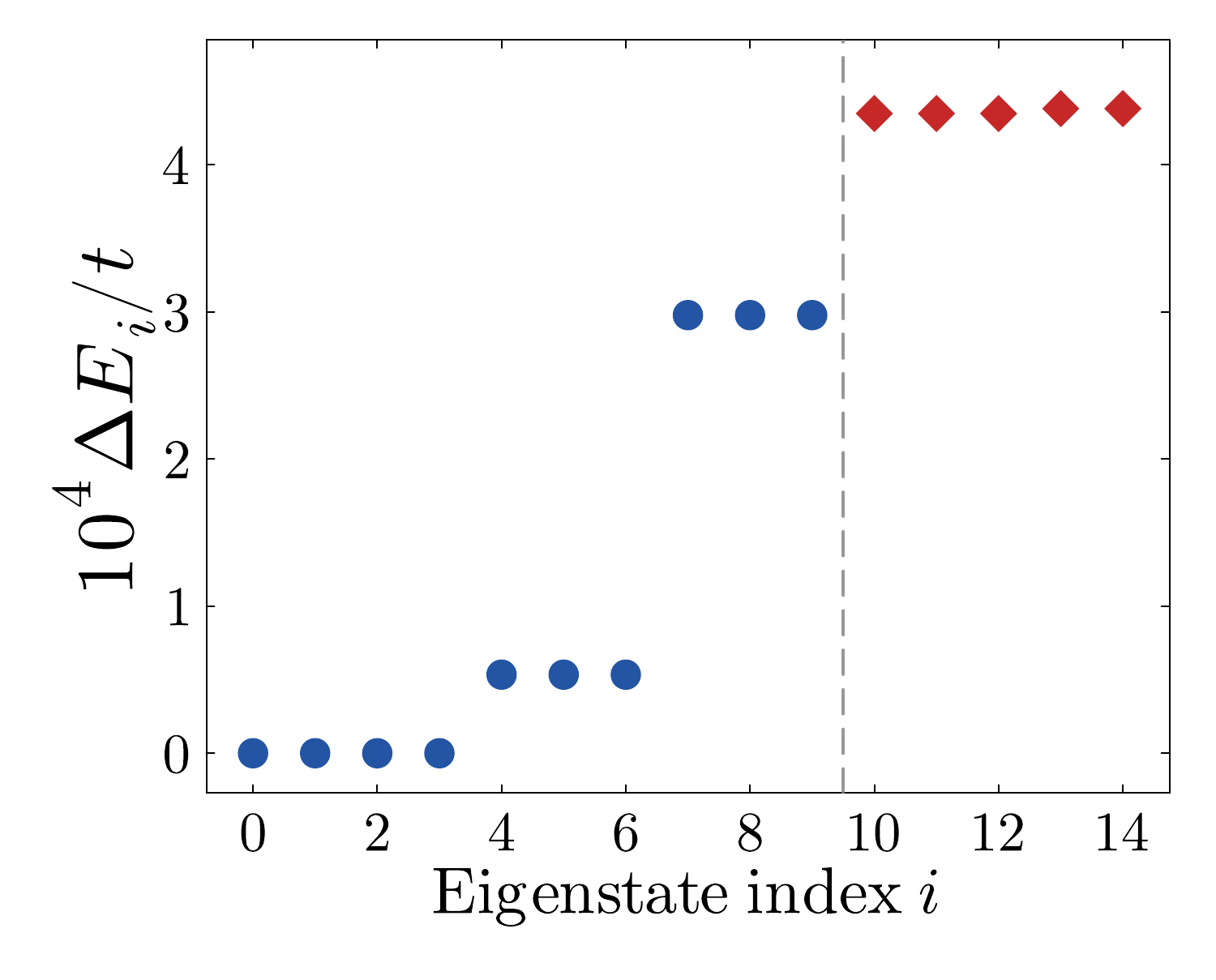}%
    \hspace{0.025\textwidth}%
    \qhpanel{0.32\textwidth}{(e)}
    {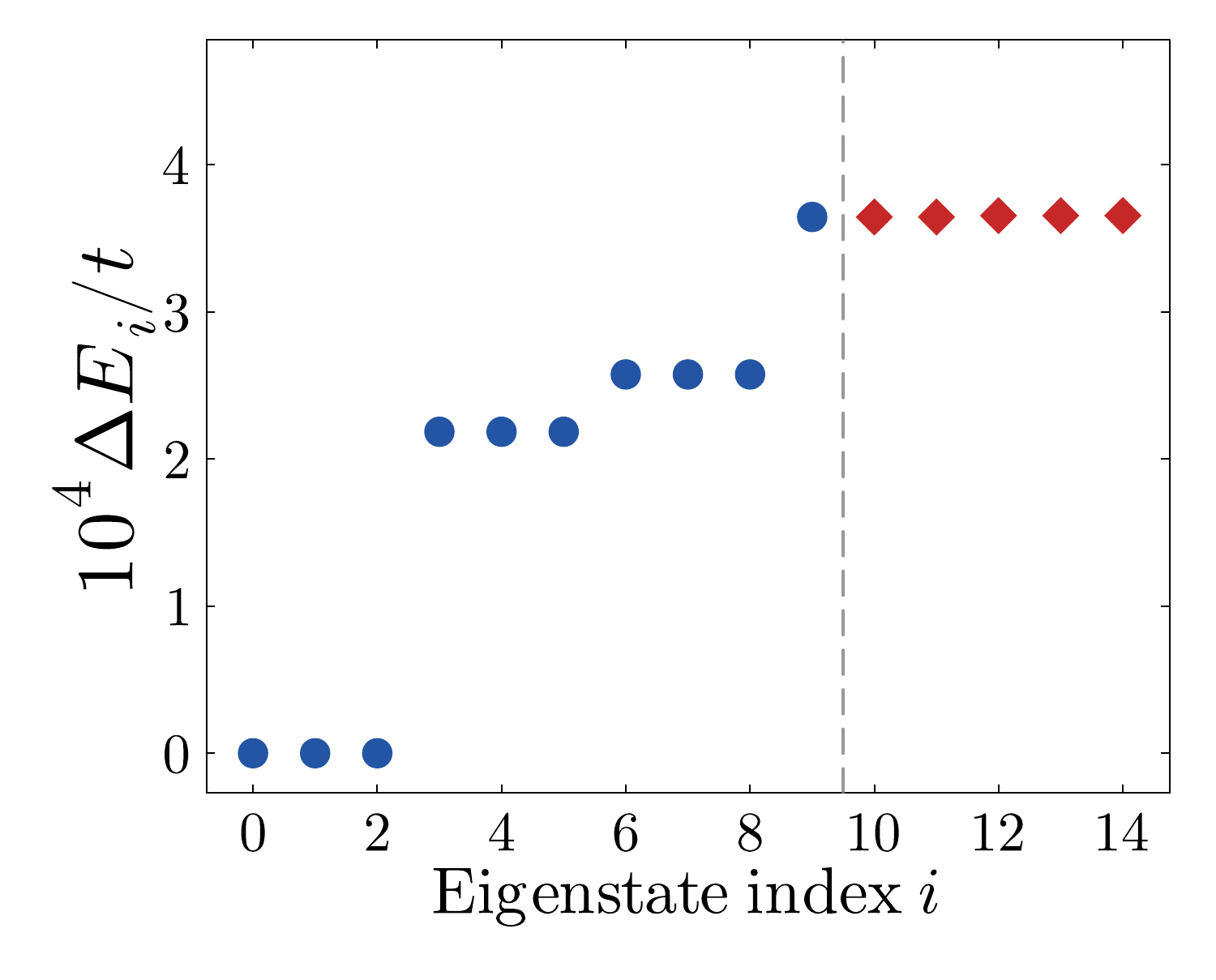}

    \par\vspace{-1.5mm}

    \caption{
    Low-energy spectra upon adding one flux quantum
    to the (a) $\nu=1/2$ Laughlin,
    (b) $\nu=2/3$ Jain, and
    (c) $\nu=1$ Moore--Read Pfaffian states.
    The corresponding system parameters
    $(N,N_\phi,n)$ are $(7,13,2)$, $(10,13,2)$,
    and $(8,7,1)$, respectively, with $t=1/30$.
    (d),(e) Quasihole spectra at $\nu=2/3$
    with $(N,N_\phi,n)=(6,7,1)$ for the
    (d) flattened and (e) unflattened LLL
    at $t=100$, corresponding to
    Fig.~\ref{fig:origin_superfluid}(f)
    of the main text.
    Calculations in (d),(e) are performed without
    LLL projection. Here $U=1$ throughout.
    The energies $\Delta E_i=E_i-E_0$ are plotted
    in ascending order. Blue circles denote the
    lowest 8, 21, 15, and 10 states in (a), (b),
    (c), and (d),(e), respectively, corresponding
    to the expected quasihole counting demarcated
    by vertical dashed lines.
    Red diamonds denote the remaining states.
    In (d),(e), a gap following the tenth state
    is observed only for the flattened LLL.
    }
    \label{sm:fig_quasihole_counting}

\end{figure*}

To further establish the nature of the FQH states
discussed in the main text, we examine the low-energy many-body
spectra upon increasing $N_\phi$ by one while keeping
the particle number and lattice fixed.
The expected quasihole counting follows from the
composite-fermion theory for $\nu=1/2$ and
$2/3$~\cite{Jain2007} and from the Moore--Read
quasihole counting for $\nu=1$~\cite{Read1996}.

For $\nu=1/2$, the addition of one flux quantum
creates a single quasihole with $N+1=8$ possible
states. For $\nu=2/3$, it creates two composite-fermion
quasiholes in the second $\Lambda$ level, which
contains seven orbitals, giving rise to
$\binom{7}{2}=21$ states. For $\nu=1$, the addition
of one flux quantum creates two quasiholes, yielding
$\binom{N/2+2}{2}=15$ states.

We consider the FQH states at $t=1/30$ for $\nu=1/2$, $2/3$ and $1$, as shown in Fig.~\ref{fig:sf_fqh_evolution} in the main text. Figure~\ref{sm:fig_quasihole_counting} shows the
corresponding quasihole spectra. For $\nu=1/2$
and $1$, we observe gaps following the expected
numbers of states (marked by dashed vertical lines). For $\nu=2/3$, the 21 lowest
states are not separated from the higher-energy
states by a pronounced gap. However, their multiplet
dimensions, $3,5,3,3,4$, and $3$, are consistent
with the decomposition of the continuum
$L=1,3$, and $5$ angular momentum multiplets
under icosahedral symmetry~\cite{Harter1989}. A similar absence of
a pronounced quasihole gap has been reported
for a different model interaction at
$\nu=2/3$~\cite{Sreejith2018}.

We further examine the quasihole spectra for the
flattened and unflattened LLL at $\nu=2/3$ with
$N=6$ and $t=100$, corresponding to
Fig.~\ref{fig:origin_superfluid}(f) of the main text.
At this hopping strength, the unflattened system
lies deep in the superfluid phase.
Upon flattening the LLL and increasing $N_\phi$ by one, we observe a gap
following the lowest ten states, which form
multiplets of dimensions $4,3$, and $3$
[Fig.~\ref{sm:fig_quasihole_counting}(d)]
consistent with the decomposition of the continuum
$L=1$ and $3$ multiplets under icosahedral
symmetry~\cite{Harter1989}, yielding an expected quasihole counting of $\binom{5}{2}=10$.
No such gap is observed in the unflattened
spectrum [Fig.~\ref{sm:fig_quasihole_counting}(e)].

\subsection{Pfaffian Overlap}
\label{sm:pfaffian_overlap}

\begin{figure*}[!t]
    \centering

    \newcommand{\pfpanel}[2]{%
        \makebox[0.36\textwidth][l]{%
            \rlap{%
                \raisebox{-\height}{%
                    \includegraphics[width=0.36\textwidth]{#2}%
                }%
            }%
            \raisebox{-3.5mm}[0pt][0pt]{%
                \normalfont #1%
            }%
        }%
    }

    \noindent
    \pfpanel{(a)}
    {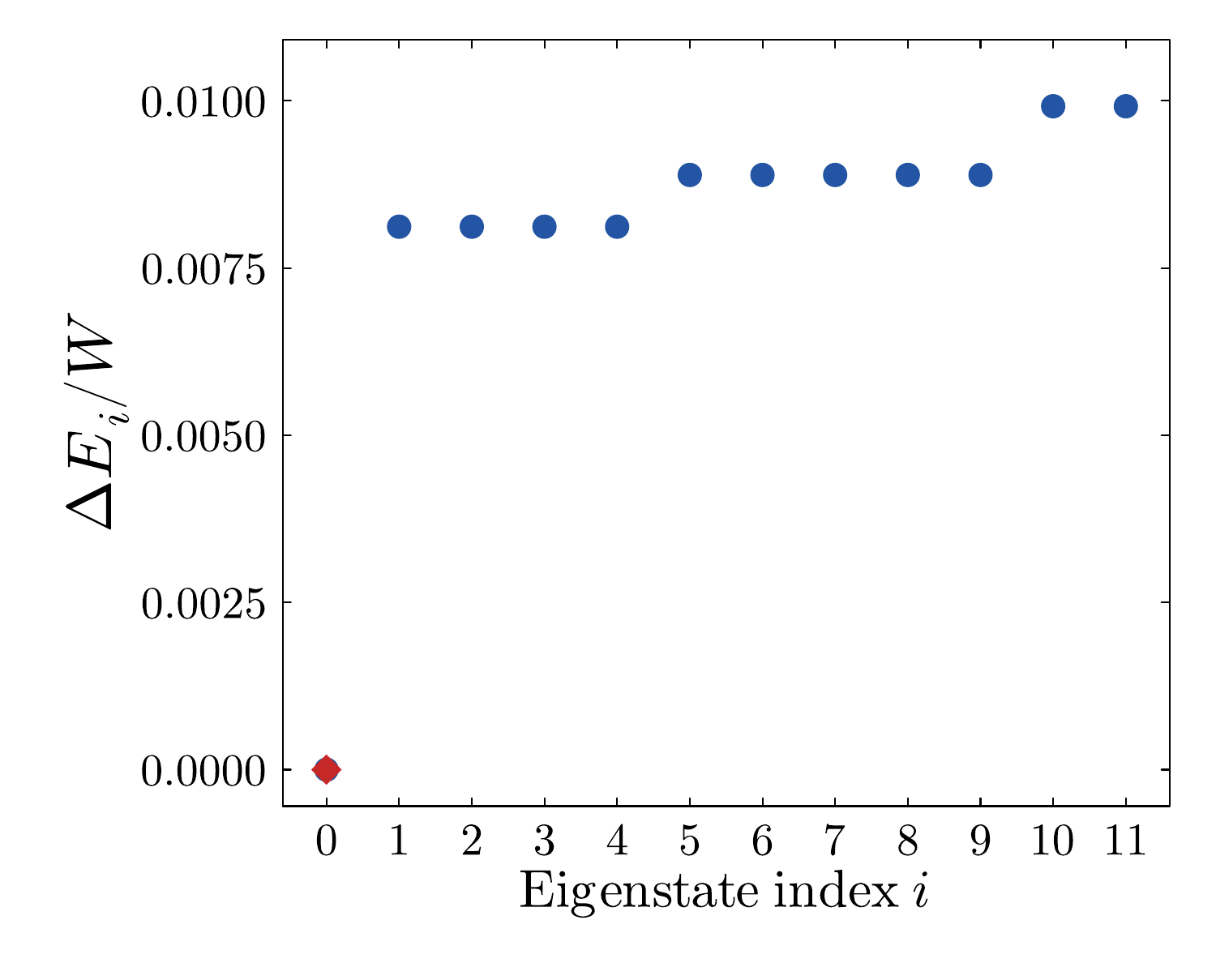}
    \hspace{0.03\textwidth}
    \pfpanel{(b)}
    {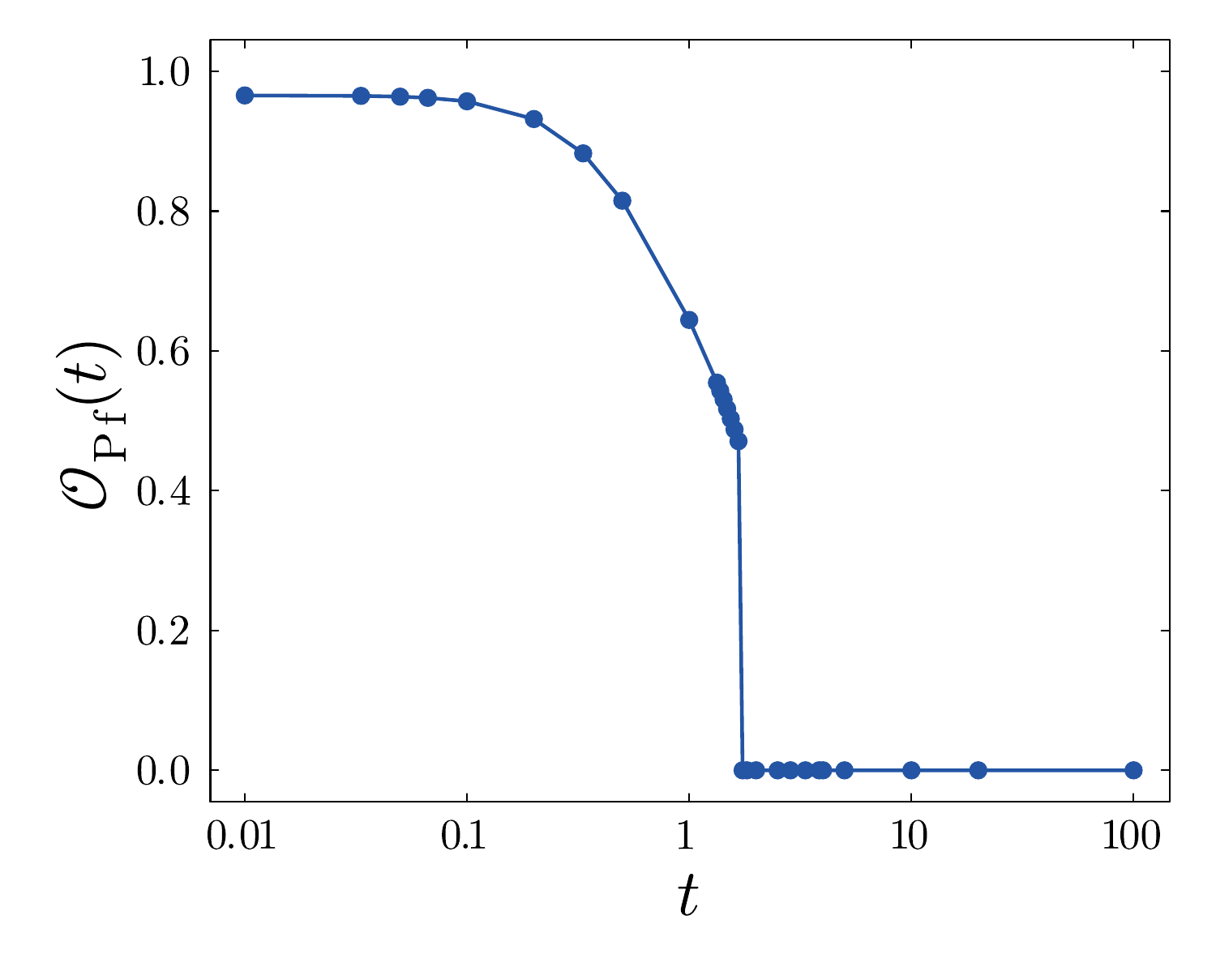}

    \par\vspace{-1.5mm}

    \caption{
    (a) Low-energy spectrum of the LLL-projected
    three-body contact interaction, with
    $\Delta E_i=E_i-E_0$. The red diamond denotes
    the Pfaffian reference state.
    (b) Squared overlap of the Pfaffian reference
    state with the ground-state manifold of the
    two-body onsite Hamiltonian as a function of
    the hopping strength $t$ at $U=1$.
    The system parameters are
    $(N,N_\phi,n)=(8,6,1)$.
    }
    \label{sm:fig_pfaffian_overlap}

\end{figure*}

To further establish the nature of the FQH state
at $\nu=1$, we calculate its overlap with a lattice
realization of the bosonic Moore--Read Pfaffian
state. In the continuum, the bosonic Moore--Read
Pfaffian state is the unique zero-energy ground
state of the LLL-projected three-body contact
interaction at $N_\phi=N-2$~\cite{Read1996}.

Motivated by this property, we construct the
Pfaffian reference state on the lattice by
diagonalizing the three-body onsite interaction
\begin{equation}
    H_3=\frac{W}{6}\sum_i
    (\tilde{b}_i^\dagger)^3\tilde{b}_i^3,
    \label{eq:three_body_pfaffian}
\end{equation}
where $W>0$ is set to unity without loss of generality and
\begin{equation}
    \tilde{b}_i=
    \sum_{\alpha=1}^{N_\phi+1}
    \psi_\alpha(i)c_\alpha
\end{equation}
is the LLL-projected bosonic annihilation operator.
Here, $\psi_\alpha(i)$ denotes the $\alpha$th
single-particle eigenstate and $c_\alpha$ annihilates
a boson in that orbital. We retain only the lowest
$N_\phi+1$ single-particle orbitals and omit the
kinetic-energy term in constructing the
reference Hamiltonian in Eq.~\eqref{eq:three_body_pfaffian}. For $(N,N_\phi,n)=(8,6,1)$, the three-body
Hamiltonian has a nondegenerate ground state
separated from the excited states by a finite
gap [Fig.~\ref{sm:fig_pfaffian_overlap}(a)].
We identify this ground state as our Pfaffian
reference state $|\Psi_{\mathrm{Pf}}\rangle$.

We consider the FQH-superfluid transition at $\nu=1$ shown in Figs.~\ref{fig:sf_fqh_evolution} and~\ref{fig:additional_diagnostics}. We calculate the squared overlap
\begin{equation}
    \mathcal{O}_{\mathrm{Pf}}(t)
    =
    \sum_{a=1}^{g(t)}
    \left|
    \langle\Psi_{\mathrm{Pf}}
    |\Psi_{0,a}(t)\rangle
    \right|^2,
\end{equation}
where $|\Psi_{0,a}(t)\rangle$ form an orthonormal
basis of the $g(t)$-fold degenerate ground-state
manifold obtained using exact diagonalization.

As shown in Fig.~\ref{sm:fig_pfaffian_overlap}(b),
the squared overlap is approximately $96.5\%$
at $t=1/30$, providing strong evidence for the
Moore--Read Pfaffian nature of the FQH state (instead of a composite Fermi liquid).
With increasing $t$, the overlap decreases
continuously before dropping abruptly to zero
at the level crossing near $t=5/3$, where the
ground state becomes fivefold degenerate. Our identification of the $\nu=1$ FQH state as the
Moore--Read Pfaffian is consistent with previous studies
of the Hofstadter--Bose--Hubbard model with on-site
repulsion~\cite{Palm2021} and of bosons in the continuum
LLL with both contact and Coulomb
interactions~\cite{Sharma2024}.


\section{Landau-level mixing and the FQHE--superfluid transition}
\label{sm:llmixing}

\begin{figure*}[!t]
    \centering

    \newcommand{\llmixpanel}[2]{%
        \makebox[0.32\textwidth][l]{%
            \rlap{%
                \raisebox{-\height}{%
                    \includegraphics[width=0.32\textwidth]{#2}%
                }%
            }%
            \raisebox{-3.5mm}[0pt][0pt]{%
                \normalfont #1%
            }%
        }%
    }


    \noindent
    \llmixpanel{(a)}
    {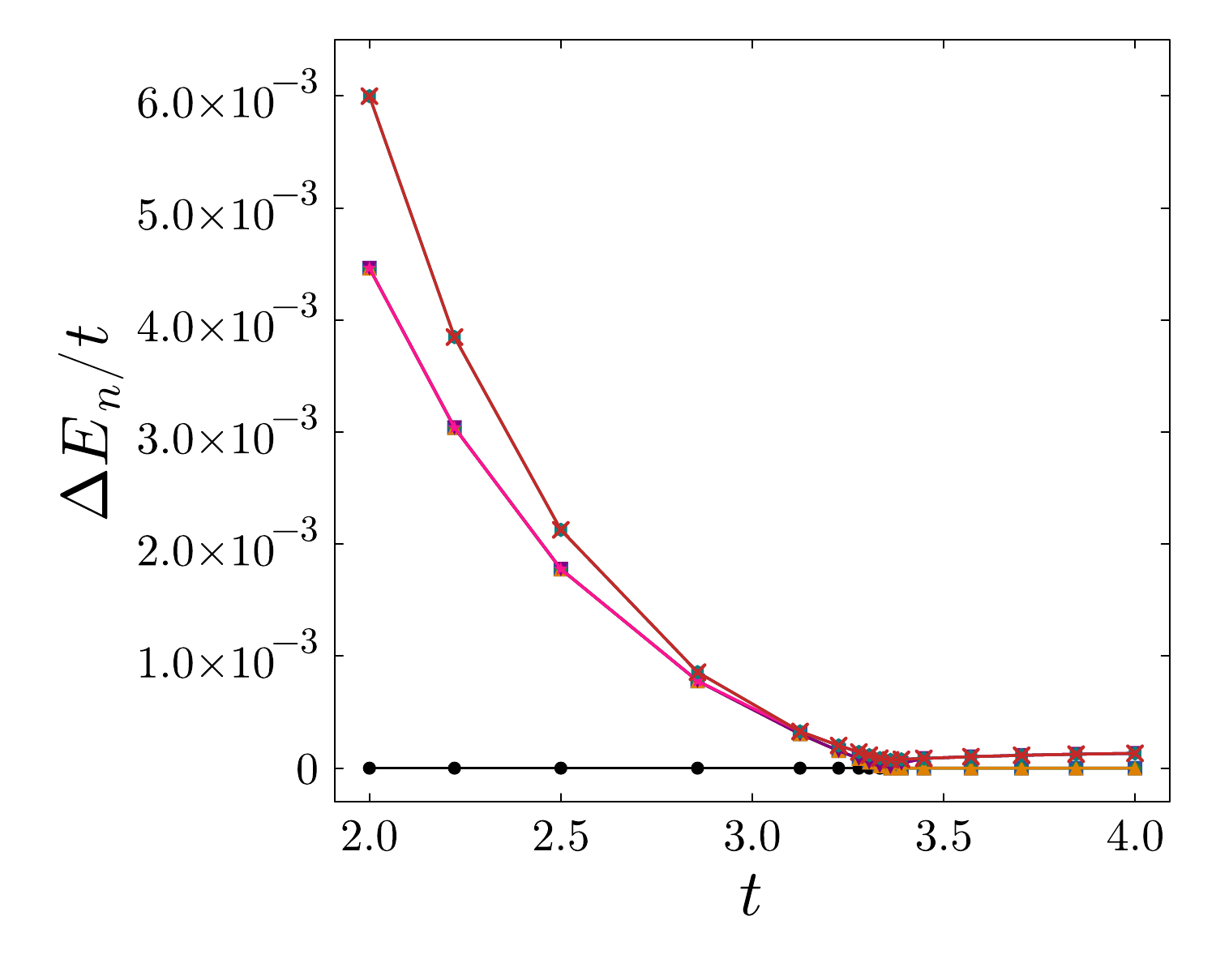}\hfill
    \llmixpanel{(b)}
    {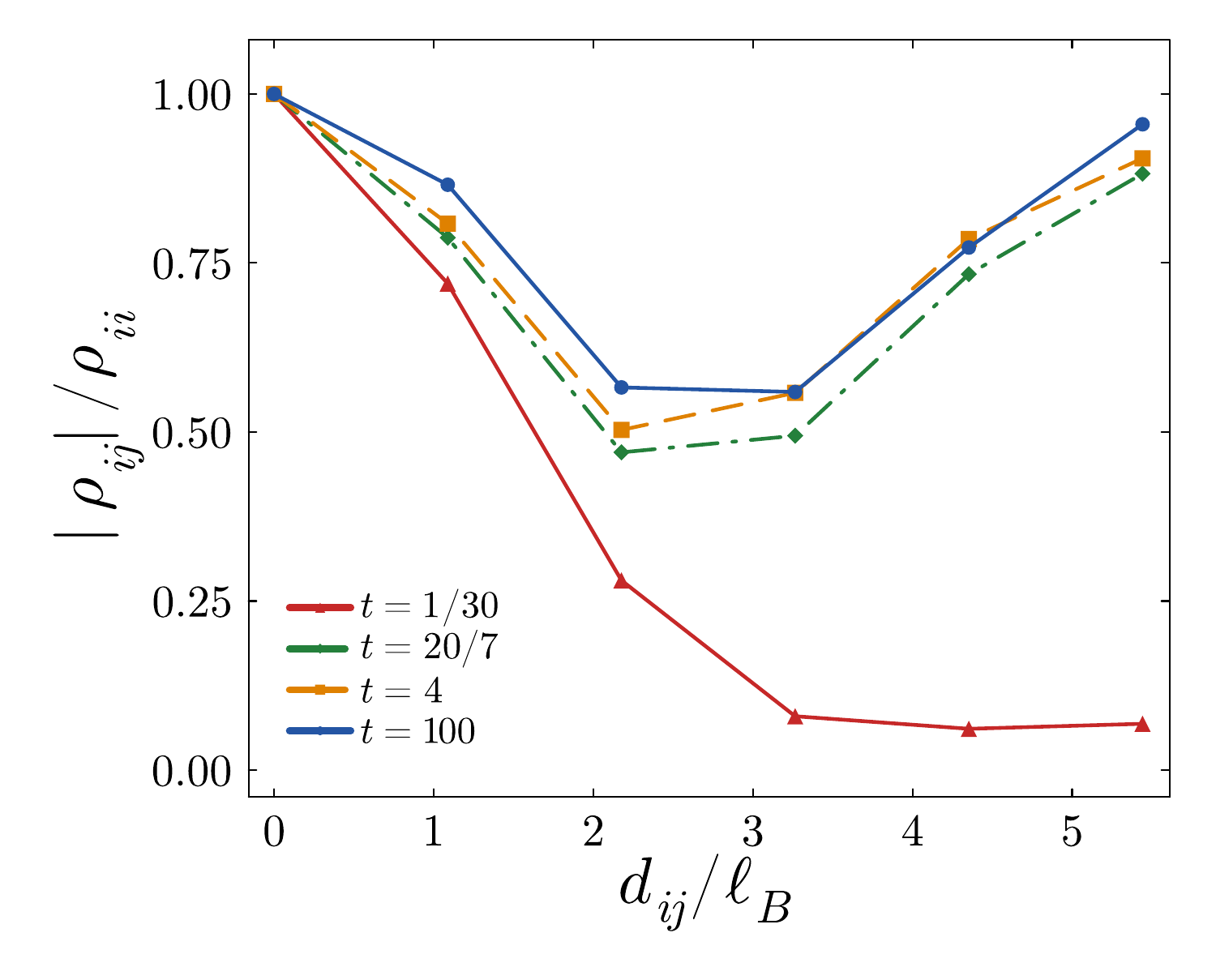}\hfill
    \llmixpanel{(c)}
    {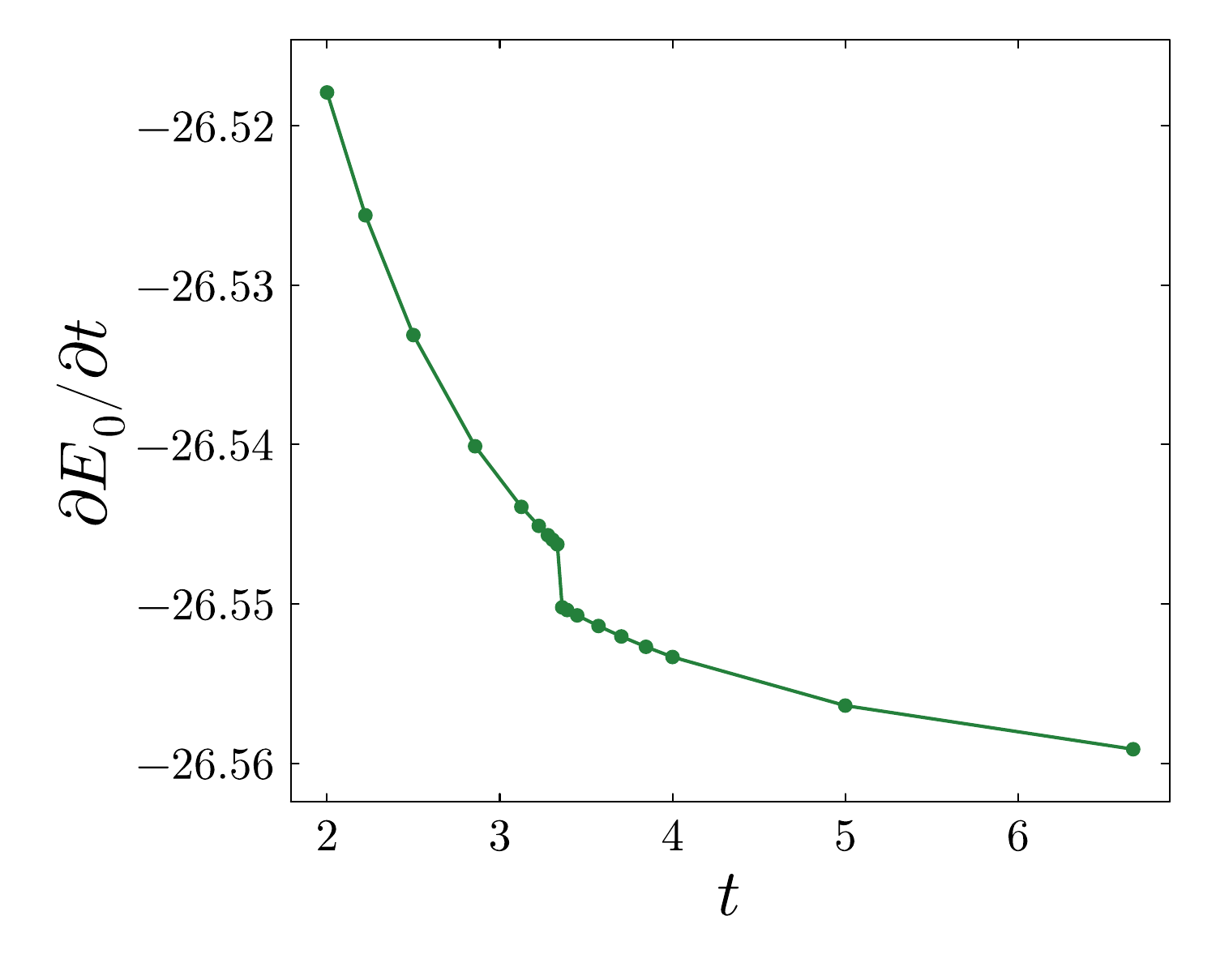}

    \par\nointerlineskip\vspace{-1.5mm}


    \noindent
    \makebox[\textwidth][c]{%
        \llmixpanel{(d)}
        {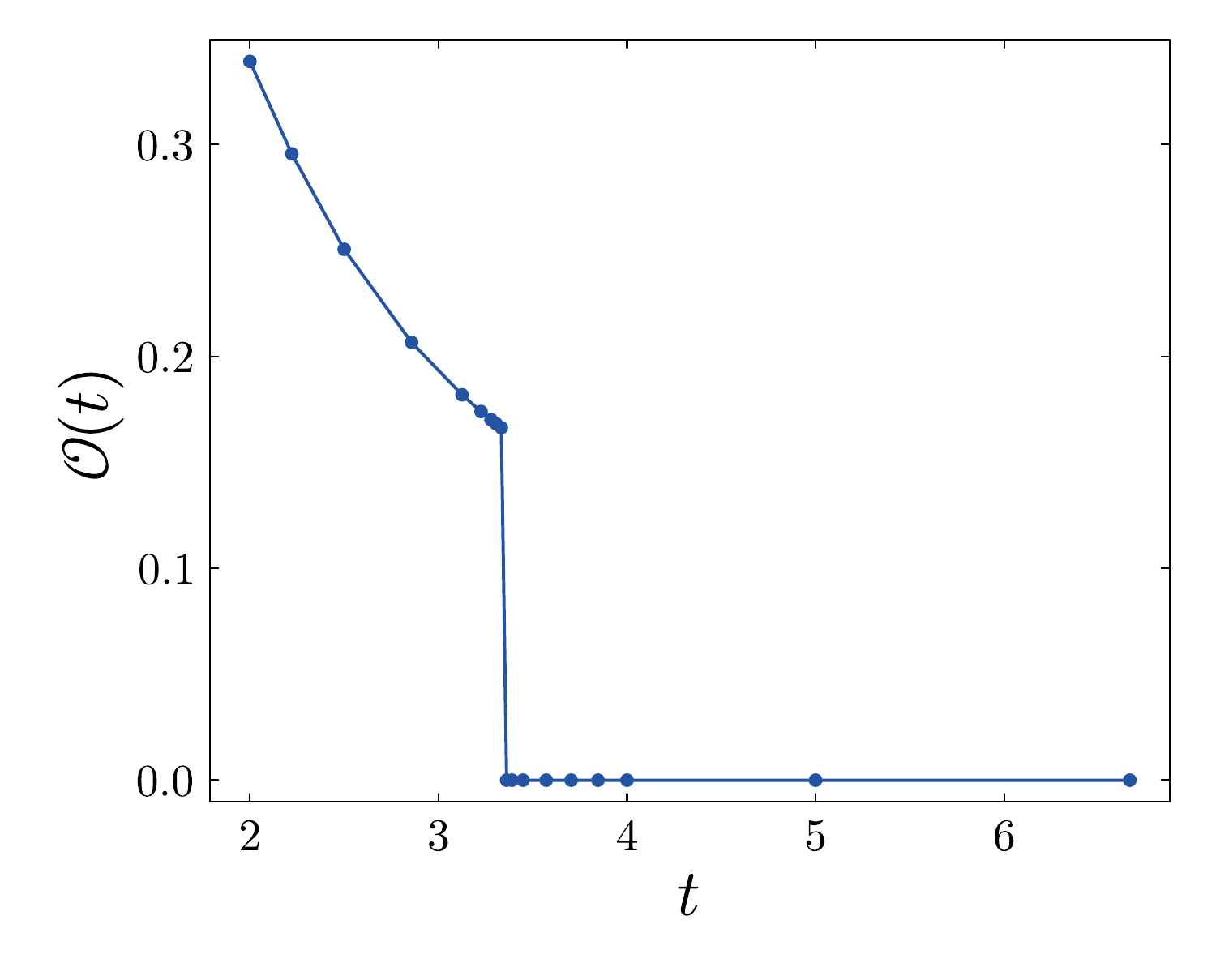}%
        \hspace{0.02\textwidth}%
        \llmixpanel{(e)}
        {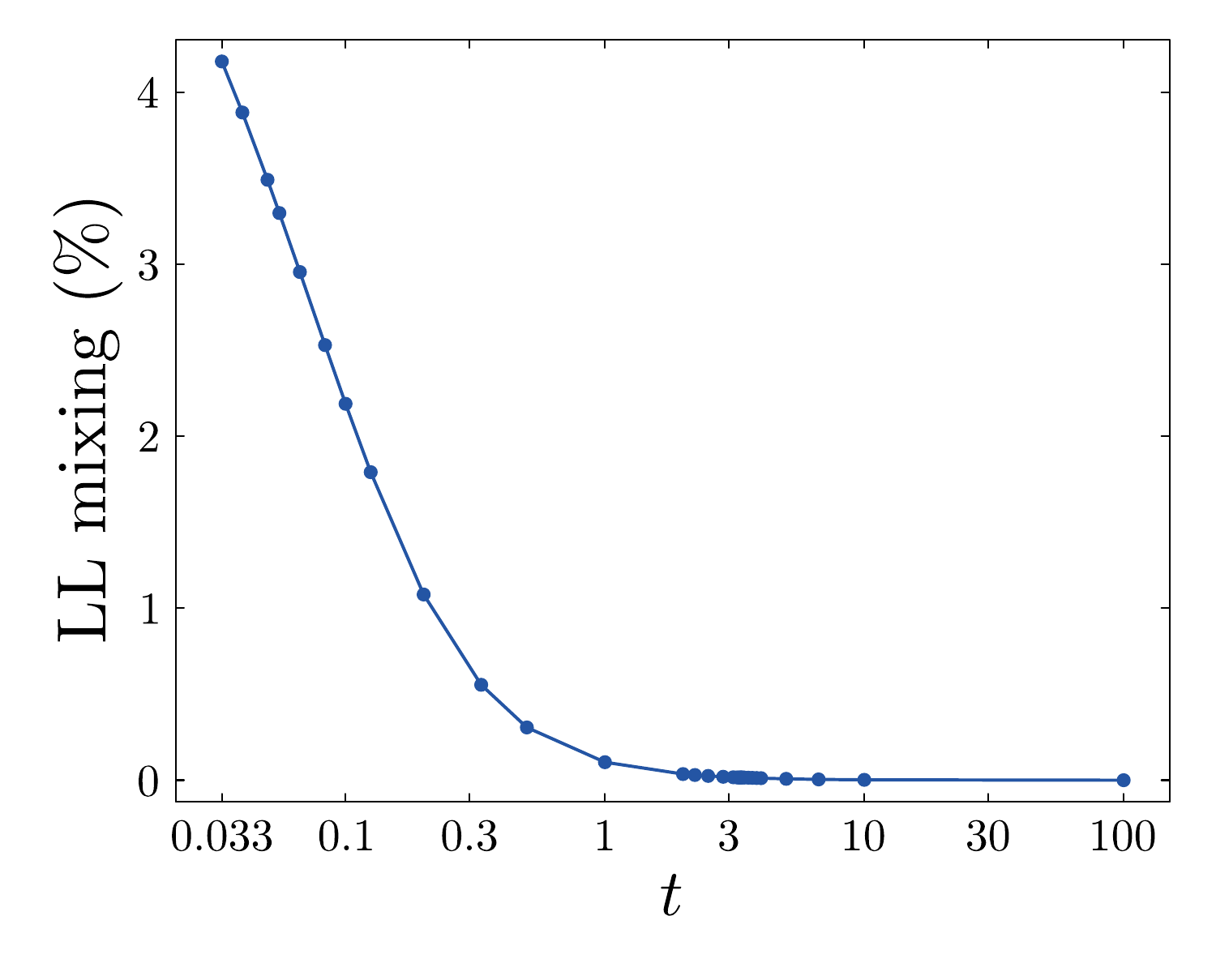}%
    }

    \par\vspace{-1.5mm}

    \setcounter{figure}{3}

    \caption{
    Results without LLL projection for $\nu=2/3$ with
    $(N,N_\phi,n)=(6,6,1)$ and $U=1$.
    (a) Eight lowest many-body eigenenergies,
    $\Delta E_n/t=(E_n-E_0)/t$, near the transition. The FQH phase has a unique ground state as expected, while the superfluid has a fourfold degenerate ground state.
    (b) Normalized one-particle correlations for
    representative hopping strengths.
    (c) Derivative of the ground-state energy with
    respect to the hopping strength $t$.
    (d) Squared overlap of the ground state with
    the reference FQH ground state at $t=1/30$.
    (e) Percentage of particles occupying higher
    Landau levels, $100f_{\mathrm{mix}}$.
    }
    \label{sm:fig_llmixing}

\end{figure*}

We show in this section that Landau level (LL) mixing, neglected in the main article, does not have significant effect on the physics considered in this work. Without projection onto the lowest Landau level (LLL),
our computational resources limit exact diagonalization
to systems containing up to six bosons. We present
results for $\nu=2/3$ with $(N,N_\phi,n)=(6,6,1)$,
retaining all single-particle orbitals of the lattice
Hamiltonian.

We quantify LL mixing through the
fraction of particles occupying higher LLs,
\begin{equation}
    f_{\mathrm{mix}}
    =1-\frac{1}{N}
    \mathrm{Tr}\left(P_{\mathrm{LLL}}\rho^{\mathsf{T}}\right),
    \label{sm:eq_llmixing}
\end{equation}
where $\rho_{ij}=\langle b_i^\dagger b_j\rangle$
is the OBDM and
$P_{\mathrm{LLL}}=\sum_{\alpha=1}^{N_\phi+1}
|\psi_\alpha\rangle\langle\psi_\alpha|$
is the projector onto the lowest $N_\phi+1$
single-particle eigenstates.

Figure~\ref{sm:fig_llmixing} shows the evolution of
the low-energy spectrum and ground-state properties
with increasing $t$. The transition near $t\approx3.4$ is accompanied by
a crossing from a nondegenerate ground state
to a fourfold-degenerate ground-state manifold
[Fig.~\ref{sm:fig_llmixing}(a)], an abrupt change in
$\partial E_0/\partial t$, and a vanishing overlap
with the reference FQH ground state at $t=1/30$
[Figs.~\ref{sm:fig_llmixing}(c),(d)]. Fig.~\ref{sm:fig_llmixing}(b) shows the single-particle coherence on
both sides of the transition. Interestingly, we observe
enhanced long-range correlations already close to the transition on
the FQH side.
Although approximately $4\%$ of the particles occupy
higher LLs at $t=1/30$, this fraction drops below
$0.02\%$ in the vicinity of the transition
[Fig.~\ref{sm:fig_llmixing}(e)], indicating that
LL mixing plays a negligible role near the transition. We hence project to the LLL for the calculations presented in the main text unless otherwise specified.

\section{Vortex configurations in the superfluid phase}
\label{sm:vortices}

\subsection{Identification of vortices}
\label{sm:vortex_identification}
We identify vortices in the superfluid regime using the
condensate wave function $\psi_i=|\psi_i|e^{i\theta_i}$
corresponding to the largest occupation of the OBDM. The local minima of the
condensate density $|\psi_i|^2$ indicate possible vortex
cores, whose presence is confirmed by examining the phase
winding around them.

For an oriented nearest-neighbor bond $j\rightarrow i$,
we define the gauge-invariant phase difference
\begin{equation}
    \gamma_{ij}=\mathrm{Arg}\left[
    e^{i(\theta_i-\theta_j-\alpha_{ij})}
    \right]\in(-\pi,\pi].
\end{equation}
The winding number associated with a triangular
plaquette $P$ is given by~\cite{Olsson03}
\begin{equation}
    w_P=\frac{1}{2\pi}
    \sum_{j\rightarrow i\in\partial P}\gamma_{ij}
    +\phi,
    \label{eq:plaquette_vorticity}
\end{equation}
where the sum is taken along the oriented boundary of
$P$ and $\phi=N_\phi/(20\times4^n)$ is the enclosed
magnetic flux with $N_{\phi}$ being the total flux threaded by the sphere in units of the flux quantum. The net winding number over the spherical surface equals
$N_\phi$. 
A winding number $w_P=+1$ ($-1$) corresponds to a
singly quantized vortex (antivortex).

For vortex cores located at lattice sites, where the
condensate phase is ill-defined, we evaluate the winding
number along a closed contour enclosing the site, replacing
$\phi$ in Eq.~\eqref{eq:plaquette_vorticity} by the total
enclosed flux in units of the flux quantum.

\begin{figure}[htbp]
    \centering

    \phasepanel{0.95\columnwidth}{(a)}
    {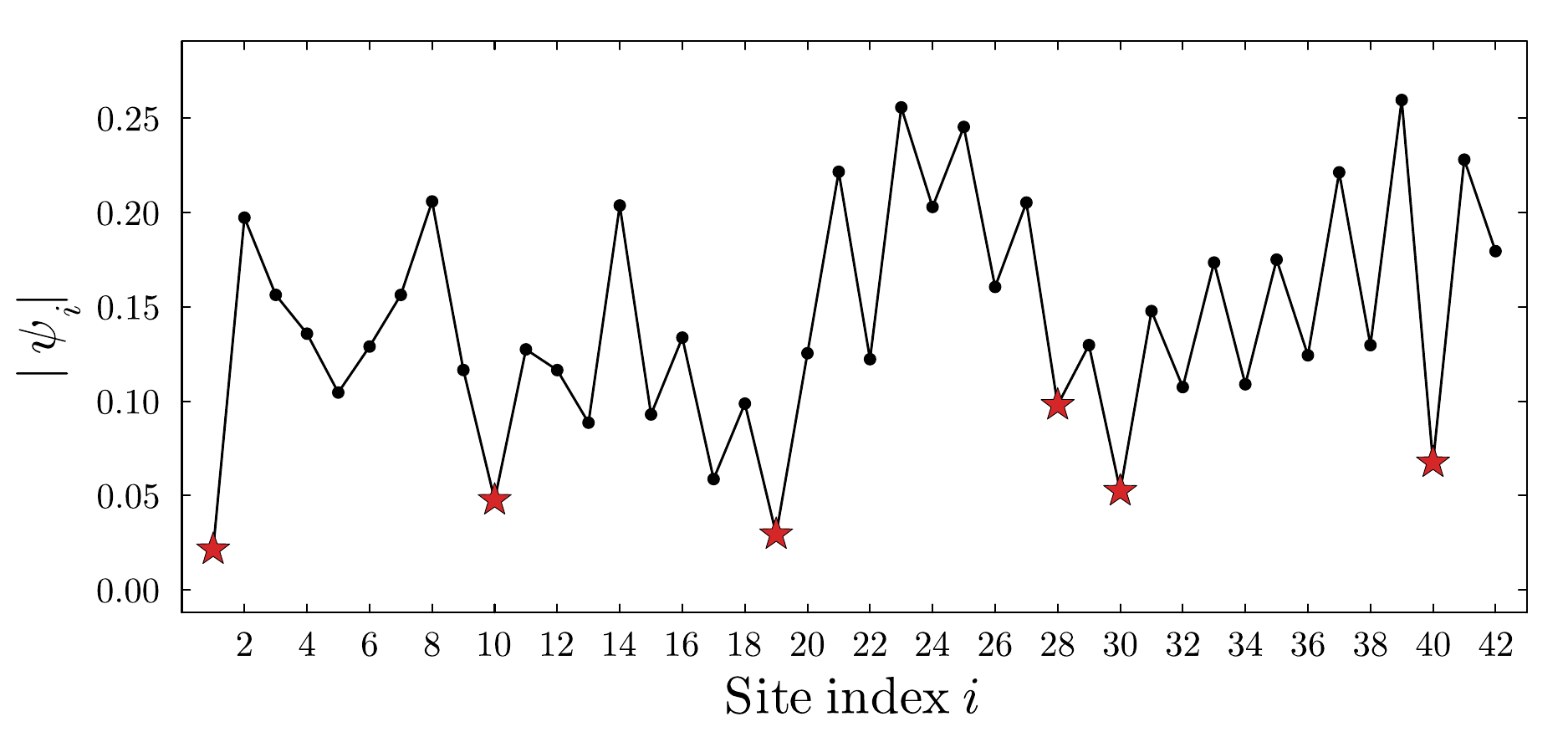}

    \par\nointerlineskip\vspace{1mm}

    \phasepanel{0.95\columnwidth}{(b)}
    {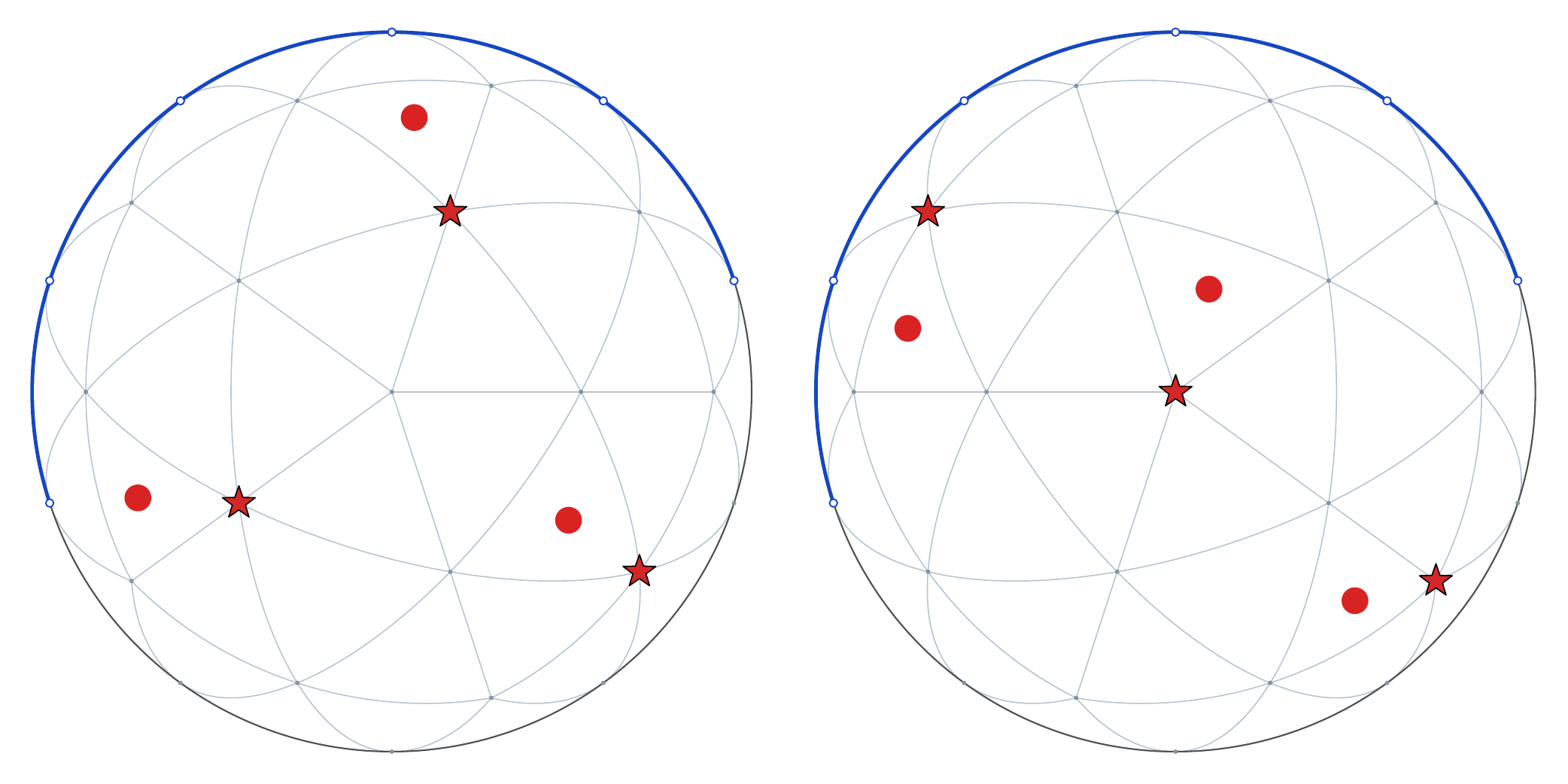}

    \caption{
    (a) Amplitude of the normalized condensate wave
    function $|\psi_i|$ as a function of the site index $i$.
    (b) Vortex configuration viewed from opposite hemispheres.
    Red stars in both panels denote the lattice sites
    corresponding to the amplitude minima. Red circles
    denote the centers of plaquettes with unit winding.
    }
    \label{fig:vortex_identification}
\end{figure}

As an illustrative example, we consider the superfluid
state at $t=100$ discussed in Sec.~\ref{sm:llmixing}
[Fig.~\ref{sm:fig_llmixing}] for $\nu=2/3$ and
$(N,N_\phi,n)=(6,6,1)$.
For a representative state of the degenerate ground-state
manifold, the amplitude of the condensate wave function
exhibits six pronounced local minima
[Fig.~\ref{fig:vortex_identification}(a)].
Figure~\ref{fig:vortex_identification}(b)
shows that the spatial distribution of these
minima is consistent with the positions of the
six vortices identified from the gauge-invariant
phase winding around the triangular plaquettes.

\subsection{Calculation of magnetic rotation operators}
\label{sm:magnetic_rotation}
In the presence of a magnetic field, a spatial
rotation of the sphere must be accompanied by a gauge transformation
to preserve the original Peierls phases of the Hamiltonian.
For a rotation $g$ belonging to the proper icosahedral
group $I$ (which leaves the icosahedron invariant), we define the magnetic rotation operator
$\hat{R}_g$ through
\begin{equation}
    \hat{R}_g b_i^\dagger \hat{R}_g^\dagger
    = e^{i\chi_i^{(g)}}b_{g(i)}^\dagger,
\end{equation}
where $g(i)$ denotes the site obtained by rotating
site $i$ and $\chi_i^{(g)}$ is a site-dependent
gauge phase.

Requiring the hopping Hamiltonian to remain invariant
under $\hat{R}_g$ gives
\begin{equation}
    \chi_i^{(g)}-\chi_j^{(g)}
    =\alpha_{g(i)g(j)}-\alpha_{ij}
    \pmod{2\pi},
\end{equation}
where $\alpha_{ij}$ is the Peierls phase associated
with hopping from site $j$ to site $i$ defined through the string gauge in the main text.
We determine the gauge phases $\chi_i$ by fixing the phase
at a reference site and successively solving the
above equation along nearest-neighbor bonds.

Using $R_g|j\rangle=e^{i\chi_j^{(g)}}|g(j)\rangle$, the corresponding single-particle rotation matrix
in the lattice-site basis is
\begin{equation}
    [R_g]_{ij}
    =e^{i\chi_j^{(g)}}\delta_{i,g(j)}.
\end{equation}

To obtain the action of the rotation in the LLL,
we express the creation operator for the $\alpha$th
LLL orbital as
\begin{equation}
    c_\alpha^\dagger
    =\sum_i\psi_\alpha(i)b_i^\dagger.
\end{equation}
Since the rotation commutes with the single-particle
Hamiltonian, the rotated LLL orbital remains within
the LLL. Its expansion in terms of the original
LLL orbitals gives
\begin{equation}
    \hat{R}_g c_\alpha^\dagger\hat{R}_g^\dagger
    =\sum_\beta
    [R_g^{\mathrm{LLL}}]_{\beta\alpha}
    c_\beta^\dagger,
\end{equation}
where
\begin{equation}
    R_g^{\mathrm{LLL}}=V^\dagger R_g V,
\end{equation}
and $V_{i\alpha}=\psi_\alpha(i)$ contains the lowest
$N_\phi+1$ single-particle eigenstates as its columns.
The undetermined common phase of the rotation
operator is fixed by matching its single-particle
character to that of the continuum angular momentum
representation with $l=N_\phi/2$.

A many-body occupation-number state is rotated by
transforming each of its constituent creation
operators according to the above prescription.
Since the many-body rotation operator $\hat{R}_g$
commutes with the Hamiltonian, a rotation of any
ground state remains within the ground-state manifold.
For a $d$-fold degenerate ground state, we therefore
construct the rotation matrix
\begin{equation}
    [D(g)]_{ab}
    =\langle\Psi_a|\hat{R}_g|\Psi_b\rangle,
    \qquad a,b=1,\ldots,d,
\end{equation}
where $\{|\Psi_a\rangle\}$ are the orthonormal
ground states. The calculated characters
$\chi(g)=\mathrm{Tr}\,D(g)$ are compared with the
character table of the icosahedral group
\cite{Harter1989} to identify the irreducible
representation of the ground-state manifold.

\subsection{Symmetry-related vortex configurations}
\label{sm:symmetry}
\begin{figure*}[!t]
    \centering

    \includegraphics[width=0.48\textwidth]
    {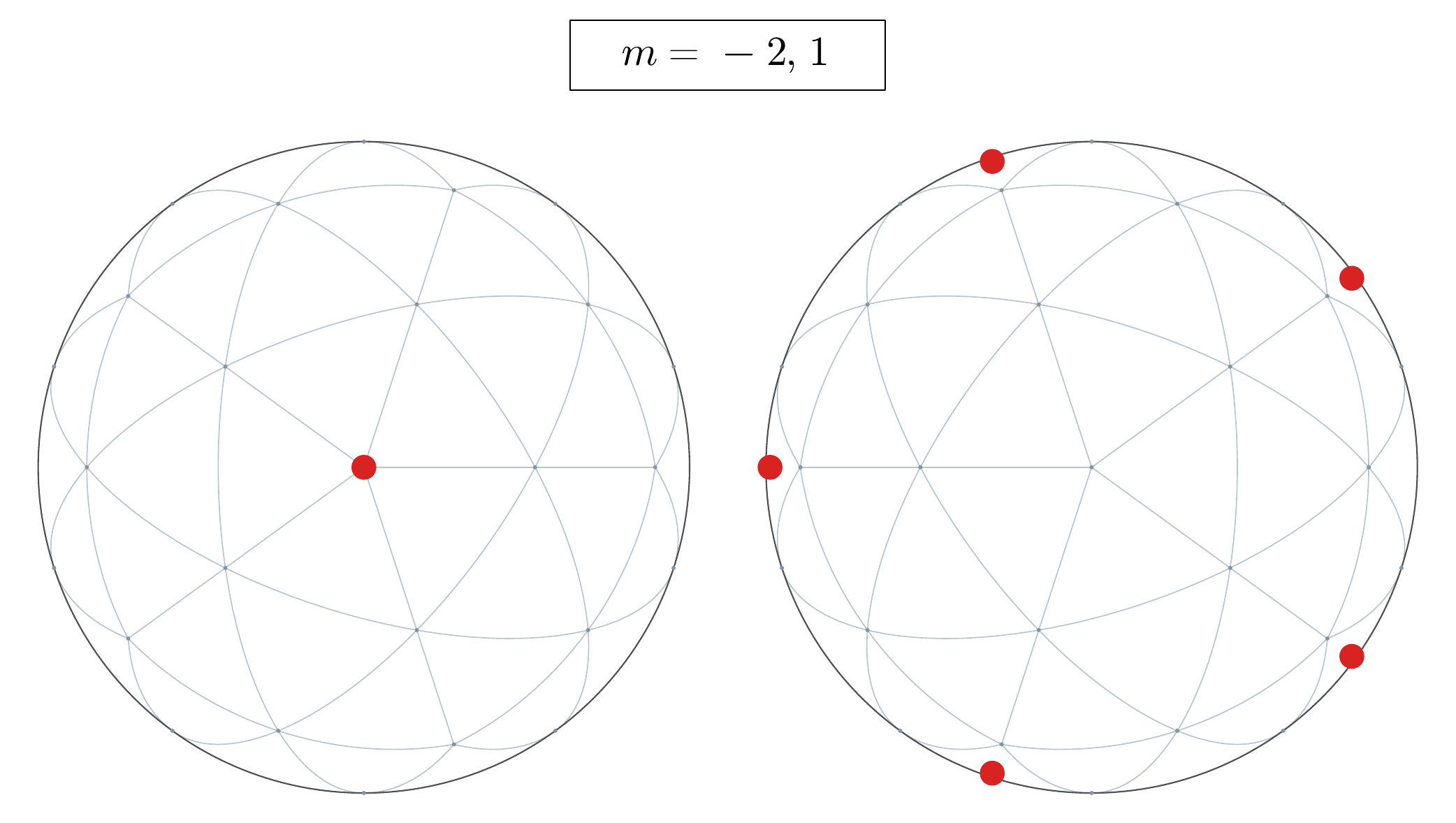}\hfill
    \includegraphics[width=0.48\textwidth]
    {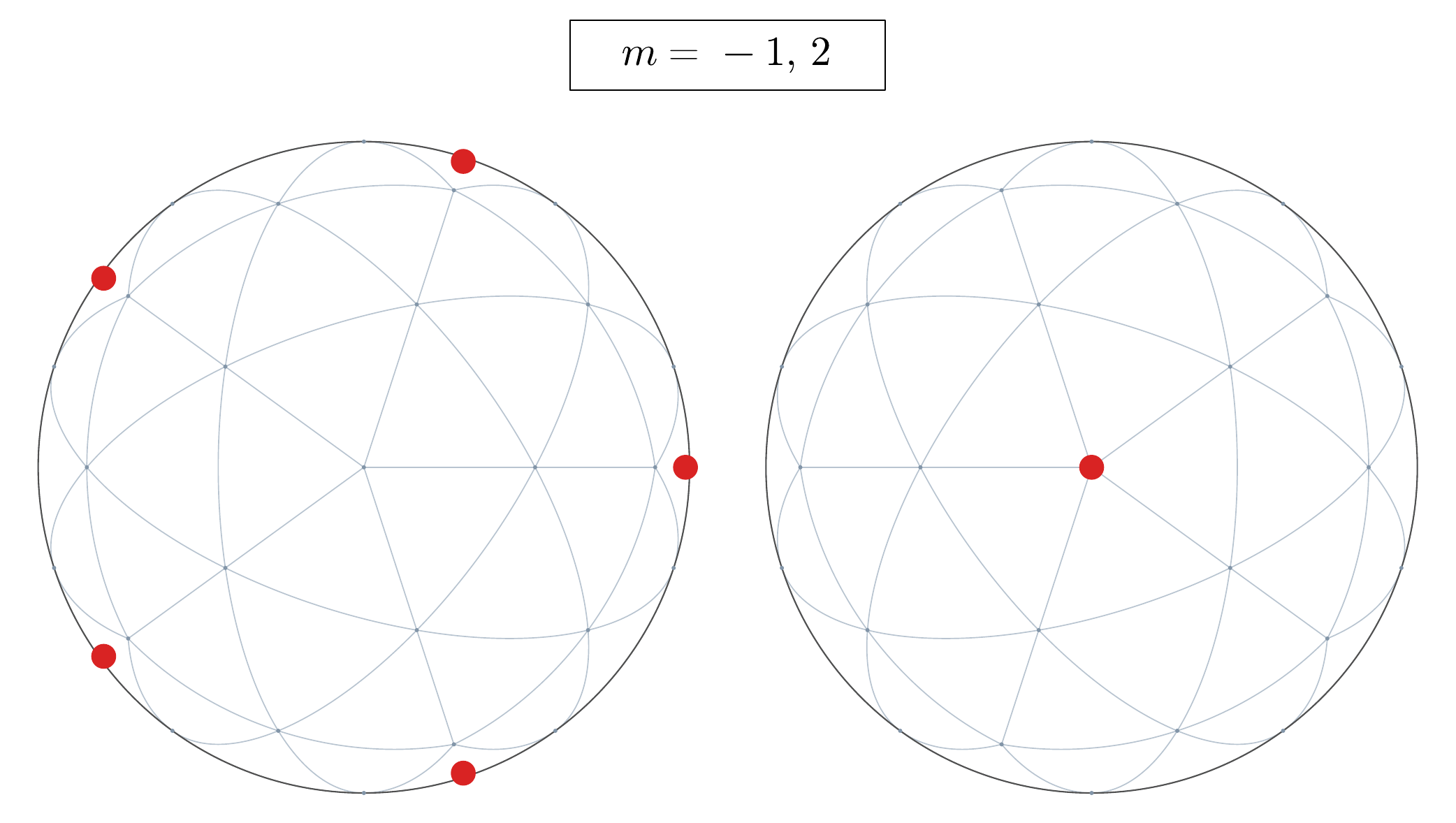}

    \par\nointerlineskip\vspace{2mm}

    \includegraphics[width=0.48\textwidth]
    {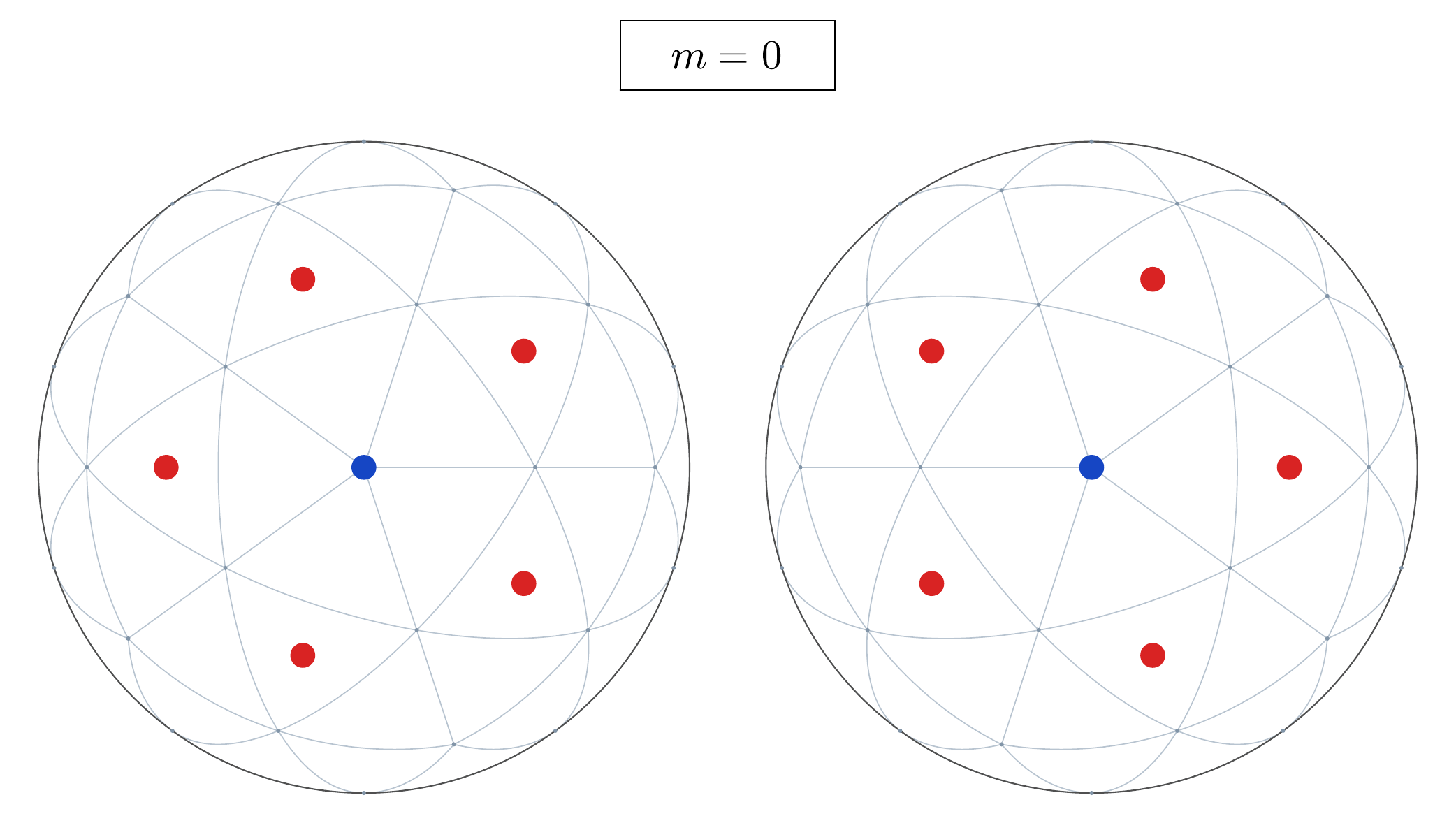}

    \caption{
    Vortex configurations of the five eigenstates of
    $\hat{R}_{C_5}$ within the degenerate superfluid
    ground-state manifold at $\nu=1$ for
    $(N,N_\phi,n)=(8,6,1)$ and $t=100$.
    Each configuration is viewed from opposite
    hemispheres. Red and blue circles denote
    winding numbers $+1$ and $-2$, respectively.
    States with identical vortex configurations are
    grouped together.
    }
    \label{fig:C5_vortices}
\end{figure*}
We consider the fivefold degenerate superfluid ground-state
manifold at $t=100$ for $\nu=1$ and $(N,N_\phi,n)=(8,6,1)$,
corresponding to the transition shown in
Fig.~\ref{fig:sf_fqh_evolution}. In general, different
states within the degenerate ground-state manifold can
exhibit different vortex configurations.
To distinguish the states within the fivefold
degenerate ground-state manifold, we construct
a symmetry-adapted basis by diagonalizing the
magnetic rotation operator $\hat R_{C_5}$
corresponding to a $72^\circ$ rotation about
the polar axis. The choice of $C_5$ is motivated
by the fact that $\hat R_{C_5}$ has five distinct
eigenvalues within this manifold, uniquely
determining the basis states up to overall phases. The resulting orthonormal eigenbasis
$\{|\Psi_m\rangle\}$ satisfies
\begin{equation}
    \hat{R}_{C_5}|\Psi_m\rangle
    =e^{i2\pi m/5}|\Psi_m\rangle,
    \qquad m=0,\pm1,\pm2.
\end{equation}
Each of these states is invariant under the fivefold
rotation up to an overall phase.

For each $|\Psi_m\rangle$, we calculate the one-particle
density matrix, extract the condensate wave function,
and evaluate the gauge-invariant winding numbers as
described previously.
The resulting vortex configurations are shown in
Fig.~\ref{fig:C5_vortices}. The states with $m=-2,1$
have identical vortex positions, as do those with
$m=-1,2$, yielding three distinct vortex configurations.
For $m\neq0$, we find six singly quantized vortices,
whereas for $m=0$, we find ten singly quantized vortices
and a winding number of $-2$ around each pole.
The net winding number is therefore $N_\phi=6$ in
all five states.

To identify the irreducible representation of the
icosahedral rotation group $I$ realized by the
ground-state manifold, we evaluate the characters
$\chi(g)=\mathrm{Tr}\,D(g)$ for all 60 proper
icosahedral rotations. For the five conjugacy classes
$(E,C_2,C_3,C_5,C_5^2)$, we obtain
\begin{equation}
    \chi=(5,1,-1,0,0),
\end{equation}
which coincides with the character of the
five-dimensional irreducible representation $H$ of $I$.

\subsection{Energetic suppression of octahedral vortex configurations}
\label{sm:octahedral_vortices}

For six vortices on a sphere, one might expect an
octahedral arrangement that maximizes their mutual
separation. Incidentally, there are five such possible octahedral arrangements on the sphere, which matches the dimensionality of the degenerate ground state manifold in the superfluid phase of Fig.~\ref{fig:sf_fqh_evolution}. We examine and rule out such site-centered
configurations by considering the superfluid phase at
$t=100$ for $\nu=1$ and $(N,N_\phi,n)=(8,6,1)$
shown in Fig.~\ref{fig:sf_fqh_evolution}.

There are five symmetry-related regular octahedra whose
vertices coincide with the edge midpoints of the original
icosahedron. These midpoints are themselves lattice sites
of the $n=1$ subdivided icosahedron. We denote the six
sites corresponding to a particular octahedron by
$i_1,\ldots,i_6$.

A general normalized single-particle wave function
within the LLL can be expressed as
\begin{equation}
    \psi_i=\sum_{\alpha=1}^{7}
    c_\alpha\varphi_\alpha(i),
    \qquad
    \sum_{\alpha=1}^{7}|c_\alpha|^2=1,
\end{equation}
where $\varphi_\alpha(i)$ are the single-particle
eigenfunctions spanning the LLL, ordered by increasing
energy. To impose zeros at the six vertices of the
octahedron, we require
\begin{equation}
    \psi_{i_a}=
    \sum_{\alpha=1}^{7}
    c_\alpha\varphi_\alpha(i_a)=0,
    \qquad a=1,\ldots,6.
\end{equation}
These conditions can be written as
\begin{equation}
    M\mathbf{c}=0,
    \qquad
    M_{a\alpha}=\varphi_\alpha(i_a),
\end{equation}
where $M$ is a $6\times7$ matrix and $\mathbf{c}=(c_1,\ldots,c_7)^T\in\mathbb{C}^{7}$.
For each of the five octahedral configurations, we find
a unique normalized solution up to an overall phase.
We further verify that the winding number around each
of the six zeros is $+1$.

The seven single-particle states of the LLL split into
a lower triplet ($T_2$) and an upper quartet ($G$)
under icosahedral symmetry. For all five octahedral
configurations, we obtain
\begin{equation}
    \sum_{\alpha=1}^{3}|c_\alpha|^2<10^{-25},
    \qquad
    \sum_{\alpha=4}^{7}|c_\alpha|^2\simeq1.
\end{equation}
Thus, an LLL wave function supporting an octahedral
arrangement of vortices lies entirely within the upper
quartet, to numerical precision.

The octahedral vortex configuration is therefore
energetically unfavorable at large $t$ due to the
single-particle energy splitting within the LLL
shown in Fig.~\ref{fig:origin_superfluid}. This rules out the five site-centered
octahedral vortex configurations considered above
and accounts for their absence in the large-$t$
superfluid regime.

\putbib[biblio_supplementary]

\end{bibunit}

\end{document}